\documentclass[twocolumn,trackchanges]{aastex701}
\usepackage{hyperref}
\usepackage{tabularx}
\usepackage{graphicx}
\usepackage{booktabs}
\usepackage{amsmath} 
\usepackage{longtable}
\usepackage{rotating}
\usepackage{comment}
\usepackage{dblfloatfix}
\usepackage{threeparttable}
\usepackage{siunitx}
\usepackage[T1]{fontenc}
\usepackage[export]{adjustbox}

\newcommand\totalobjects{11}
\newcommand\totalflares{13}

\newcommand\mum{$\mathrm{\mu m}$}

\shorttitle{NIR Flares from Substellar Objects in the ONC}
\shortauthors{Ju et al.}
\received{September 9, 2026}
\revised{October 22, 2026}
\accepted{October 26, 2026}

\begin{document}
\widowpenalty=0 
\clubpenalty=0
\title{Storms are Brewing in Orion: The First Near-Infrared Catalog of Flaring Substellar Objects in the Orion Nebula Cluster}

\newcommand{\UWAstro}{Department of Astronomy, University of Wisconsin--Madison,
    475 N.~Charter St., Madison, WI 53706, USA}
\newcommand{\UWPhysics}{Department of Physics, University of Wisconsin--Madison,
    2320 Chamberlin Hall, 1150 University Ave., Madison, WI 53706, USA}
\newcommand{\WiCOR}{Wisconsin Center for Origins Research, University of Wisconsin--Madison,
    475 N.~Charter St., Madison, WI 53706, USA}
\newcommand{\UMichAstro}{Department of Astronomy, University of Michigan,
    Ann Arbor, MI 48109, USA}
\newcommand{\Harvard}{Center for Astrophysics $\vert$ Harvard \& Smithsonian, 60 Garden Street, Cambridge, MA 02138, USA}
\newcommand{\JHUAPL}{Johns Hopkins University Applied Physics Laboratory, 11100 Johns Hopkins Rd, Laurel, MD 20723, USA}
\newcommand{\TCDublin}{School of Physics, Trinity College Dublin, The University of Dublin, College Green, Dublin 2, Ireland}
\newcommand{\STScI}{Space Telescope Science Institute,  3700 San Martin Drive, Baltimore, MD 21218, USA}
\newcommand{\UZurichAstro}{Department of Astrophysics, University of Zürich, Winterthurerstrasse 190,
8057 Zurich, Switzerland}
\newcommand{\UTAstro}{Department of Astronomy, University of Texas at Austin, 2515 Speedway, Austin, TX 78712, USA}
\newcommand{\UFlorida}{Department of Astronomy, University of Florida, 211 Bryant Space Science Center, Gainesville, FL 32611, USA}
\newcommand{\CUBoulder}{Astrophysical \& Planetary Sciences, University of Colorado Boulder, 2000 Colorado Ave, Boulder, CO 80309, USA}
\newcommand{\MIT}{Department of Physics, Massachusetts Institute of Technology, 77 Massachusetts Avenue, Cambridge, MA 02139, USA}
\newcommand{\IfA}{Institute for Astronomy, University of Edinburgh, Royal Observatory, Blackford Hill, Edinburgh, EH9 3HJ, UK}
\newcommand{\UCSC}{Department of Astronomy and Astrophysics, University of California, Santa Cruz, Santa Cruz, CA 95064, USA}
\newcommand{\JHU}{Department of Physics and Astronomy, Johns Hopkins University, 3400 N. Charles Street, Baltimore, MD 21218, USA}

\author[orcid=0009-0000-5553-3291, sname={Ju}]{Maggie Ju} 
\affiliation{\UWPhysics}
\affiliation{\WiCOR}
\email[show]{mju22@wisc.edu}

\author[orcid=0000-0001-7493-7419, sname={Soares-Furtado}]{Melinda Soares-Furtado}
\affiliation{\UWPhysics}
\affiliation{\WiCOR}
\affiliation{\UWAstro}
\email{mmsoares@wisc.edu}

\author[orcid=0000-0002-9521-9798, sname={Limbach}]{Mary Anne Limbach}
\affiliation{\UMichAstro}
\email{mlimbach@umich.edu}

\author[orcid=0000-0001-7246-5438, sname={Vanderburg}]{Andrew Vanderburg}
\altaffiliation{Alfred P.~Sloan Research Fellow}
\affiliation{\Harvard}
\email{andrew.vanderburg.astro@gmail.com}

\author[orcid=0000-0002-0583-0949, sname={Howard}]{Ward S. Howard}
\affiliation{\CUBoulder}
\email{Ward.Howard@colorado.edu}

\author[orcid=0009-0008-5864-9415, sname={Kotten}]{Brooke Kotten}
\altaffiliation{NSF Graduate Research Fellow}
\affiliation{\UMichAstro}
\email{bkotten@umich.edu}

\author[orcid=0000-0002-4592-8799, sname={Capistrant}]{Benjamin K.~Capistrant}
\affiliation{\UFlorida}
\email{bcapistrant@ufl.edu}

\author[orcid=0000-0003-2015-5029, sname={McCarthy}]{Allison M. McCarthy}
\affiliation{\TCDublin}
\email{MCCARA45@tcd.ie}

\author[orcid=0000-0001-7255-3251, sname={Cugno}]{Gabriele Cugno}
\affiliation{\UZurichAstro}
\email{gabriele.cugno@uzh.ch}

\author[orcid=0000-0003-1863-4960, sname={De Furio}]{Matthew De Furio}
\affiliation{\UTAstro}
\email{defurio@utexas.edu}

\author[orcid=0000-0001-9811-568X, sname={Kraus}]{Adam L.~Kraus}
\affiliation{\UTAstro}
\email{alk@astro.as.utexas.edu}

\author[orcid=0000-0002-0140-4475, sname={Barry-Taylor}]{Aster G. Barry-Taylor}
\altaffiliation{Fannie and John Hertz Foundation Fellow}
\affiliation{\UMichAstro}
\email{agtaylor@umich.edu}

\author[orcid=0000-0003-3008-1975, sname={Wilson}]{Mikayla J. Wilson}\altaffiliation{NSF Graduate Research Fellow}
\affiliation{\UCSC}
\email{mijawils@ucsc.edu}

\author[orcid=0000-0002-1699-2222, sname={O'Toole}]{Cian O'Toole}
\affiliation{\TCDublin}
\email{cotoole3@tcd.ie}

\author[orcid=0000-0002-0786-7307, sname={Robberto}]{Massimo Robberto}
\affiliation{Space Telescope Science Institute, 3700 San Martin Dr, Baltimore, MD 21218, USA}
\affiliation{\JHU}
\email{robberto@stsci.edu}

\author[orcid=0009-0008-9086-8095, sname={Schrader}]{Merle A. Schrader}
\affiliation{\TCDublin}
\email{schradem@tcd.ie}

\author[orcid=0000-0001-6251-0573, sname={Faherty}]{Jacqueline K. Faherty}
\affiliation{Department of Astrophysics, American Museum of Natural History, New York, NY, USA}
\email{jfaherty@amnh.org}

\author[orcid=0000-0001-8943-9148, sname={Ashtari}]{Reza Ashtari}
\affiliation{\JHUAPL}
\email{reza.ashtari@jhuapl.edu}

\author[orcid=0009-0002-2901-8661, sname={Barrera}]{Kaylee Barrera}
\affiliation{\Harvard}
\email{kbarrera@fas.harvard.edu}

\author[orcid=0009-0004-7835-3356, sname={Garza}]{Matson Garza}
\affiliation{\Harvard}
\email{mgarza@fas.harvard.edu}

\author[orcid=0000-0002-7352-7941, sname={Stevenson}]{Kevin Stevenson}
\affiliation{\JHUAPL}
\email{kevin.stevenson@jhuapl.edu}

\author[orcid=0000-0002-1652-420X, sname={Strampelli}]{Giovanni M. Strampelli}
\altaffiliation{Newton International Fellow}
\affiliation{\IfA}
\email{gstrampelli@roe.ac.uk}

\author[orcid=0000-0003-3980-7808, sname={Tang}]{Yao Tang}
\affiliation{\UCSC}
\email{ytang62@ucsc.edu}

\author[orcid=0000-0003-0489-1528, sname={Vos}]{Johanna Vos}
\affiliation{\TCDublin}
\email{johanna.vos@tcd.ie}

\begin{abstract}The JWST/NIRCam time-series program GO~\#8155 monitored over a hundred young substellar worlds in the Orion Nebula Cluster ($1-3$\,Myr). In our subsequent analysis, we found many forms of variability expected at these young ages; however, we did not anticipate the detection of flare candidates extending into the planetary-mass regime. In just 36\,hr of observations, we identify 13 short-duration flare candidates on \totalobjects{} sources spanning the planetary-mass ($9.3^{+3.8}_{-2.7}\,M_\mathrm{J}$) to low-mass stellar ($81.5^{+18.0}_{-53.3}\,M_\mathrm{J}$) regime. 
We detect brightening events ranging from about $0.6-10$\% and fit a suite of flare models, deriving amplitudes of $0.006-0.105$\,mag, equivalent durations of $0.4-9.6$\,min, and in-band energies of $10^{31}-10^{33}$\,erg. 
Three hosts have simultaneous dual-band coverage. In one case, the flare is apparently more energetic at $2.50$\,\mum{} than at $1.62$\,\mum{} (the opposite of the usual trend for hot flare emission), potentially indicating dust reprocessing or energy release at a magnetically coupled source-disk interface. Assuming the events arise from photospheric magnetic reconnection, we derive model-dependent minimum surface magnetic fields of $12-228$\,G (these values would be lower if the flares instead arise from object--disk magnetic reconnection). Longer, uninterrupted monitoring is needed to establish the flare-frequency distribution and determine the physical origin of the candidate flares. Nevertheless, recovering this many candidates in such a brief baseline suggests that flaring may be common even at planetary masses at extremely young ages.
\end{abstract} 

\section{Introduction}\label{sec:intro}
\par At a distance of ${\sim}390$\,pc, the Orion Nebula Cluster (ONC) is the nearest region of active high-mass star formation \citep[e.g.,][]{menten2007,Kounkel2017,Dzib2026}. 
The core's youth (${\sim}1$\,Myr; \citealt{Jeffries2007MNRAS,DaRio2010ApJ}) together with its proximity makes it one of the best laboratories for studying the earliest stages of star and planet evolution. 
The cluster hosts a rich population of stars and substellar objects, including brown dwarfs (BDs) and planetary-mass objects (PMOs) \citep[e.g.,][]{lucasroche2000,Gennaro2020}. 

As the census of PMOs begins to emerge from recent JWST surveys \citep[e.g.,][]{langeveld_jwstniriss_2024, DeFurio2025ApJL, Damian2025AJ}, attention is shifting from demographics to physical characterization. 
One aspect of this characterization is magnetic activity.
Young PMOs have deep convective layers whose motion produces stress in their magnetic fields. When oppositely oriented magnetic flux tubes suddenly realign, magnetic energy converts to thermal and kinetic energy and results in a flare, a transient burst of electromagnetic radiation. This accelerates charged particles that subsequently heat the surrounding plasma and produce broadband emission \citep[e.g.,][]{Feigelson1999ARA&A,Kowalski2024LRSP}. 
Since flares trace the presence and strength of magnetic fields, they provide one of the few direct probes of magnetic activity in objects too faint for detailed spectroscopic diagnostics.


\par Time-domain photometry from \textit{Kepler} \citep{Kepler}, \textit{Kepler}'s \textit{K2} mission \citep{K2}, the Transiting Exoplanet Survey Satellite (TESS; \citealt{Ricker2015}), the James Webb Space Telescope (JWST; \citealt{JWST}), and a range of ground-based telescopes have produced an extensive record of stellar flares. 
Studies range from large statistical surveys \citep[e.g.,][]{Kowalski2009AJ, West2011AJ, Morales-Calderon2011ApJ, Yang2019, Lin2019, Gunther2020, Ilin2021, Yang2023, Lin2024, Seli2025} to specific stellar populations \citep[e.g.,][]{Walkowicz2011, Shibayama2013, Medina2020, Feinstein2024, Galetta2025} to individual stars such as the M dwarf GJ\,1243, which alone yielded thousands of flares and was used to construct the prototypical classical flare model \citep{davenport2014,hawley2014}.
These datasets have enabled the construction of flare-frequency distributions (FFDs) that link flare energy and rate to stellar mass, rotation, and age \citep[e.g.,][]{davenport2019,Ilin2021,Feinstein2024,Murray2022MNRAS}. 
Most recently, \cite{Capistrant2026ApJ} derived FFDs for a volume-complete sample of all M dwarfs within 15\,pc observed by TESS, compiling a comparison of existing M dwarf flare catalogs (their Figure 8).

Magnetic activity has also been observed in the ONC in a wide range of wavelengths. The Chandra Orion Ultradeep Project (COUP), a 13.2-day X-ray survey \citep{Getman2005}, detected X-ray emission from M6--M9 brown dwarfs, which extends down to ${\sim}30\,M_\text{J}$, finding numerous flares alongside quiescent coronal emission, with fractional X-ray luminosities and flare rates comparable to those of low-mass ONC stars \citep{Preibisch2005}. 
Furthermore,  with COUP, \citet{Caramazza2007A&A} found that at an age of ${\sim}1$\,Myr, low-mass stars and intermediate-mass objects have very similar flare frequencies. 
The absence of significant change in activity across the stellar/substellar boundary points to effective temperature, which sets the atmospheric ionization fraction, as the primary control on magnetic activity in cool objects. 
In the mid-infrared, \textit{Spitzer}'s YSOVAR survey captured stellar flares in the ONC \citep{Morales-Calderon2011ApJ}, but no time-domain surveys have detected flaring counterparts in the low-substellar and planetary mass regime prior to this work. 

\par This study uses time-series data from GO~\#8155 \citep{GO8155}, a program leveraging JWST's Near-Infrared Camera (NIRCam).
NIRCam's wavelength range is well-suited to the cool temperatures of BDs and PMOs, and its spatial resolution and sensitivity can detect and isolate Jupiter-mass objects in the crowded ONC field \citep{luhman2024}. One unexpected outcome of this survey has been the discovery of many flare-like events extending into the planetary-mass regime. In our literature review, we found only one brief prediction of flares on planetary-mass worlds from \cite{2011AJ....141...51L}, wherein the authors predicted that young giant planets undergoing magnetospheric accretion might have magnetic-reconnection flares, analogous to young stars. However, the predicted observable was radio emission, rather than near-infrared (NIR) flaring we report here. The unexpected detection of flares into the planetary-mass regime motivated our study of this newly identified flaring population.
    
The goal of this work is to construct the first NIR catalog of flaring substellar objects in the ONC into the planetary-mass regime. We identify flaring sources, characterize their flare morphology and host masses, and use simultaneous dual-band photometry to constrain flare energies and color at the lowest masses yet probed. This extends time-domain studies of magnetic activity from the stellar into the planetary-mass regime.

The remainder of this paper is organized as follows. Section~\ref{sec:methods} describes the data and methods, Section~\ref{sec:results} presents our results, Section~\ref{sec:discussion} discusses their implications and physical interpretation, and Section~\ref{sec:conclusion} concludes.

\section{Data and Methods}\label{sec:methods}

\subsection{JWST NIRCam Light Curves}
\par In September 2025, GO~\#8155 obtained two 18-hour windows of data with a 29.5-hour gap, each observed simultaneously in the F162M (1.62\,\mum{}) and F250M (2.50\,\mum{}) bandpasses with a 64-second cadence \citep{GO8155}. 

\par Light curve generation and source physical parameter estimation, such as masses derived using spectral energy distribution (SED) fits from archival photometry, are described in detail in \citet{Limbach2026}. 
Source centroids were flagged by hand, yielding more than one hundred targets in F162M and approximately 500 in F250M, each assigned a unique STORM catalog identifier by \citet{Limbach2026}. 
Given that the F162M detector covers one-quarter the area of the F250M detector, most sources have only 2.50\,\mum{} light curves.
For dual-band sources, we refer to objects by their F250M identifier throughout.
A fraction of unextincted high-mass brown dwarfs and most stars are bright enough in the NIR to saturate the detectors. 
Although precise light curves can be extracted from saturated sources \citep[see][]{Limbach2026}, we limit the scope of this paper series to the 252 unsaturated targets in our observation due to the higher prevalence of artifacts in saturated light curves.

\subsection{Flare Candidate Identification and Modeling}\label{modelingFlares}
\par We initially identified flares by eye as short-duration brightening events spanning multiple consecutive cadences. We applied a 10$\times$ binning to reduce the noisiness of photometric scatter in our visual inspection and retained the candidates whose flare-like morphology persisted. 

To separate genuine flares from instrumental artifacts, we rejected single-frame spikes and inspected the pixel-level images, retaining only events whose flux increase originated from the source PSF.
For some observations, we found flux offsets between visits that may be instrumental rather than astrophysical, so we re-normalize the visits to have the same median, which does not significantly impact our analysis results in Table \ref{tab:bursters} due to implementation of a Gaussian process (GP) subtraction.

\par For each flare candidate, we used the point-to-point scatter, $f_\mathrm{sc}$, as the photometric uncertainty on each flux measurement, defined as
\begin{equation}
    f_\mathrm{sc} = \frac{f_\mathrm{MAD} \times 1.4826}{\sqrt{2}},
\end{equation} 
where $f_\mathrm{MAD}$ is the median absolute deviation (MAD) of the differences between consecutive flux points.
The factor 1.4826 converts the MAD to a Gaussian-equivalent standard deviation, and the $1/\sqrt{2}$ factor corrects for the differencing of two independent measurements.
This uncertainty ranged from $0.2\%-1.0\%$ across all our targets, with the median flux value in each visit and bandpass normalized to unity.
 
\par To examine each flare independently of the underlying substellar variability, we mask the time segment containing the flare by eye and model the remaining, out-of-flare flux with a GP, implemented with \texttt{tinygp} \citep{tinygp}.
We choose a Matérn-3/2 kernel, which captures the correlated variability without overfitting \citep{Li2022MNRAS}.
We subtracted the GP mean from the flux to get the flattened flux and added the uncertainty in quadrature with the GP standard deviation to get the flattened uncertainty.

\par We fit four flare models to our unbinned light curves to determine the amplitude and timescales: the classical profile of \citet{TovarMendoza2022AJ}, a symmetric Gaussian, and two piecewise asymmetric models: a Gaussian rise with exponential decay, and a Gaussian rise with impulsive and gradual decay components.
The classical and asymmetric models follow the morphology of magnetic reconnection events and have replicated the energy release for flares on young M dwarfs \citep{Mamonova2026A&A}, motivating our usage for this low-mass sample. The Gaussian accounts for peaks that appear symmetric after flattening. 
We adopt the best-fitting model as the one with the lowest Bayesian information criterion (BIC), which penalizes higher model complexity.

We quantified the significance of each flare candidate by finding the signal-to-noise ratio (SNR) with a matched filter test. First, we isolated the best model of the flare. Next, we fit a spline to the full, original light curve with \texttt{keplersplinev2} \citep{keplersplinev2}, iterating through breakpoint spacings between 0.1 and 2 days and selecting the one that minimized the BIC. After subtracting the best spline fit, we calculated the matched filter response by finding the dot product between the model and the light curve at each timestamp. Finally, we divided the maximum of the response (at the flare) by the standard deviation of the response elsewhere in the light curve to get the SNR, which is reported in Table~\ref{tab:bursters}.

\begin{figure}[]
    \centering
    \includegraphics[width=0.95\linewidth]{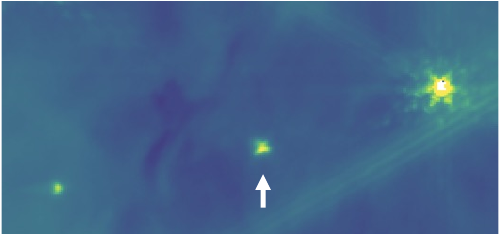}
    \caption{The candidate flaring source STORM\,55 has a spatially extended disk. Image is in the F162M band.}
    \label{fig:Storm55}
\end{figure}

\begin{figure*}[ht!]
\centering
\includegraphics[scale=0.6, valign=t]{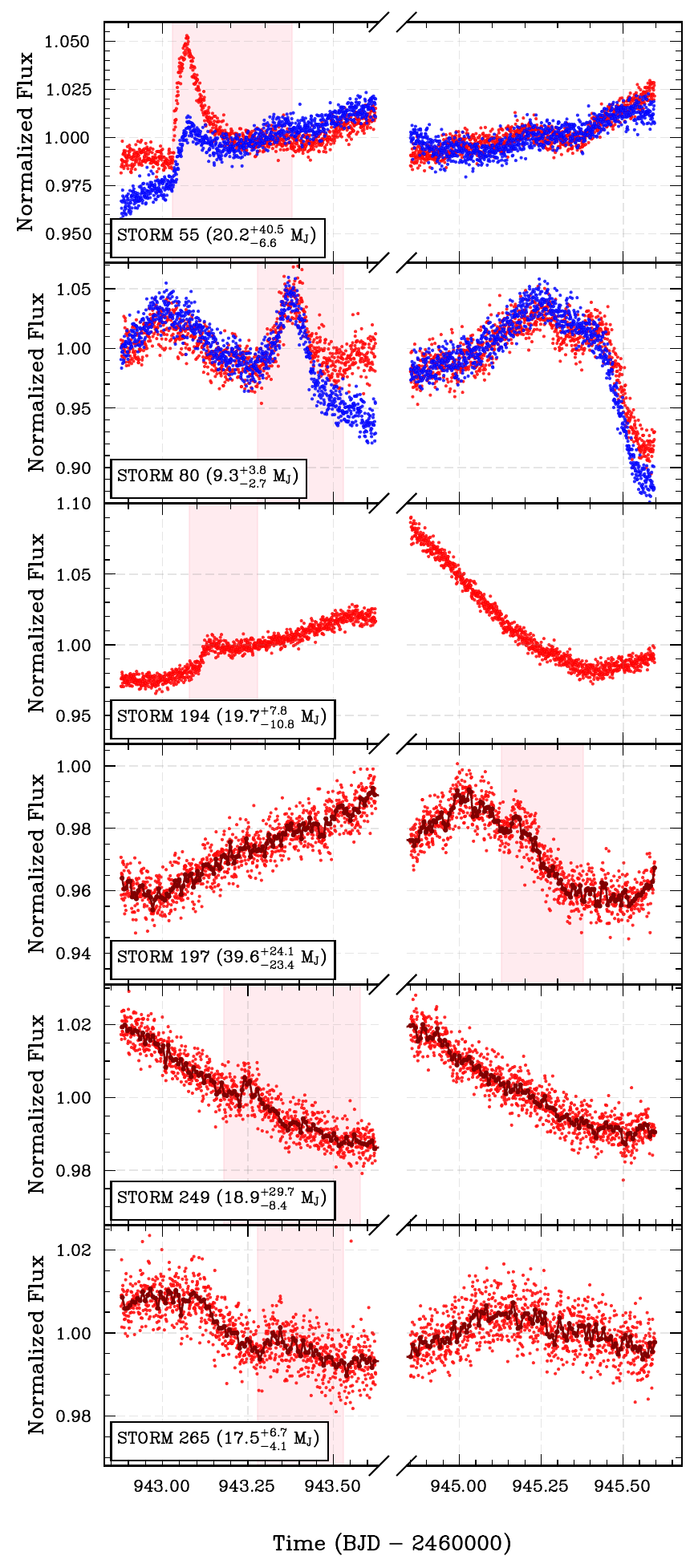}
\includegraphics[scale=0.6, valign=t]{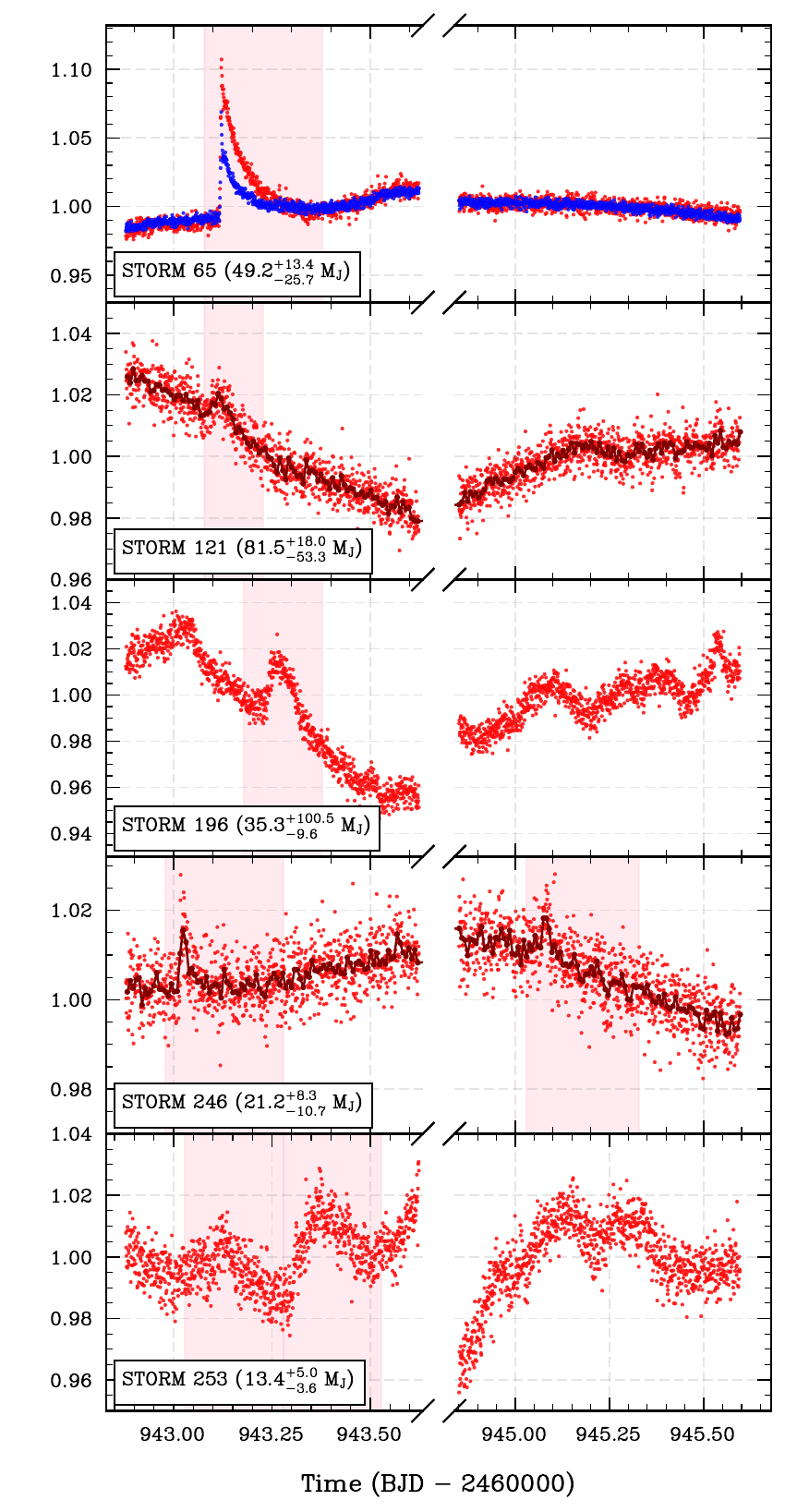}

\caption{Normalized-flux JWST/NIRCam light curves for the \totalobjects{} objects with flare-like events identified in the ONC from GO~\#8155. Each panel shows one source, with F162M in blue and F250M in red, and the flaring segment as masked during the GP-only fit portion of the analysis is shaded in pink. For light curves with higher apparent noise, a binning is overlaid to make the flare more clear. The flares appear as short brightening events superposed on slower-evolving baseline variability, and their morphologies range from impulsive spikes (e.g., STORM\,65) to blunter peaks (e.g., STORM\,194). Full photometric parameters are listed in Table~\ref{tab:bursters}. Some of the events shown here are extremely marginal detections (STORMs 197, 253, and 265 only have candidate events detected at $<3\sigma$), whereas others are much more confident (STORMs 55, 65, 80, 194, and 246 all have flaring events detected at $>7\sigma$). Note the 1.23 day observation gap between visits.}
\label{fig:light_curves_a}
\end{figure*}

Our final sample comprises bursts that appeared by eye to be consistent with the sharp, ``classical'' flare shape \citep{davenport2014, TovarMendoza2022AJ}, peaks with a $>3\sigma$ significance, and $<3\sigma$ peaks whose blunter shape we hypothesized could be due to dust reprocessing of the flare emission. STORM\,55's systematics-corrected light curve was affected by the presence of a spatially extended disk (see Figure~\ref{fig:Storm55}), so we used the ``raw'' light curve without systematics correction instead. The normalized light curves for our sample of flaring targets are shown in Figure~\ref{fig:light_curves_a}.

\subsection{Physical Flare Characteristics}

\par Using the best fit model, we convert the relative flux amplitude, $f_\mathrm{rel}$, to a magnitude,
\begin{equation}
    m = -2.5\log(1+f_\mathrm{rel}),
\end{equation} 
where $m<0$ denotes brightening.
We define the flare amplitude as $|m|$ and report it in Table~\ref{tab:bursters} as $A_{1.62}$ (where available) and $A_{2.50}$.

\par The classical and symmetric flare models characterize flare duration using the full width at half-maximum (FWHM), whereas the asymmetric models separately report the rise and decay times. 
To compare flares consistently across all models, we calculate the flare's equivalent duration (ED). 
The ED measures the length of time the flaring object would need to radiate at its quiescent luminosity to emit the same energy as the flare, making it a convenient measure of flare strength \citep{Gershberg1972Ap&SS}. 
After normalizing the quiescent flux to unity, we computed the ED as
\begin{equation}
    \mathrm{ED} = \int_{t_\mathrm{start}}^{t_\mathrm{end}} (F(t) - 1) dt
\end{equation}
where $F(t)$ is the flare flux. The ED is then used to calculate the flare energy, given by
\begin{equation}\label{eq:energy}
    E_\mathrm{flare} = L_{0}\,\mathrm{ED},
\end{equation}
where $L_0$ is the quiescent luminosity.

Since we measured the ED within a single NIRCam filter, we restrict $L_0$ to the quiescent luminosity emitted in that same bandpass. 
We adopted the bolometric luminosity $L_\mathrm{bol}$ and effective temperature $T_\mathrm{eff}$ of each source from SED fits to the photometric sources described in \citet{Limbach2026}, which also provide the masses listed in Table~\ref{tab:bursters}.

To estimate what fraction of each source's bolometric luminosity is sampled by the GO~\#8155 monitoring bands, we performed an additional post-processing calculation on the disk-inclusive retrieval branch. For each posterior draw, we reevaluated the intrinsic photospheric model spectrum, excluding both extinction and the empirical disk/excess component, and computed the photospheric bolometric luminosity by integrating over the same wavelength range used for the main luminosity calculation. We then integrated the intrinsic photospheric spectrum through the F162M and F250M throughput curves to estimate the bandpass-weighted luminosity in each filter. Specifically, for filter $j$ we compute
\begin{equation}\label{eq:filter_lum}
    f_j =
    \frac{\int F_{\lambda,\rm phot}(\lambda)\,T_j(\lambda)\,d\lambda}
         {\int F_{\lambda,\rm phot}(\lambda)\,d\lambda},
\end{equation}
where $F_{\lambda,\rm phot}$ is the intrinsic photospheric model spectrum and $T_j(\lambda)$ is the filter throughput curve, normalized to unit peak transmission (also, see the caveat on energy versus photon counting calculations in Section \ref{photsVsE}). Thus, $f_j$ represents the fraction of the model photospheric bolometric luminosity falling within the F162M or F250M bandpass. We repeat this calculation for posterior samples from each retrieval, finding the median and 16th--84th percentile range for both $f_{\rm F162M}$ and $f_{\rm F250M}$, along with the corresponding posterior estimate of $L_{\rm bol}$. Since $L_\mathrm{bol}$ is already extinction-corrected in the SED fit, $L_0$ requires no additional dereddening.

We used the median $f_j$ in our calculation of the quiescent luminosity, $L_{0} = f_j\,L_\mathrm{bol}$ and subsequently the flare energy. We assumed that the flux in each bandpass is dominated by the source's photosphere. We note that if there is contribution from a disk (e.g., IR excess) in the system, then the inferred flare energy would be underestimated.
We evaluated these expressions independently in F162M and F250M to obtain the energies $E_{1.62}$ and $E_{2.50}$. 
We report these values in Table~\ref{tab:bursters}.

\begin{table*}[ht!]
\begin{threeparttable}
\centering
\small
\setlength{\tabcolsep}{3.8pt}

\caption{Flaring substellar and planetary-mass sources in the Orion Nebula Cluster. Model codes denote the symmetric Gaussian model (S), the classical flare profile (\citealt{TovarMendoza2022AJ}; C), the asymmetric model with a Gaussian rise and single-exponential decay (A1), and the asymmetric model with a Gaussian rise and double-exponential decay (A2). The retrieval of mass and temperature estimates is described in \citet{Limbach2026}.}
\label{tab:bursters}

\begin{tabular*}{\textwidth}{@{}cccccrrrrrrrrcc@{}}
\toprule
\footnotesize{STORM} & \footnotesize{R.A.} & \footnotesize{Decl.}
& \multicolumn{2}{c}{\footnotesize{BIC model}}
& \multicolumn{2}{c}{\footnotesize{SNR}}
& \multicolumn{2}{c}\footnotesize{Amplitude}
& \multicolumn{2}{c}{\footnotesize{ED}}
& \multicolumn{2}{c}{\footnotesize{Flare energy}}
& \footnotesize{Mass} 
& \footnotesize{$T_{\mathrm{eff}}$} \\

\cmidrule(lr){4-5}
\cmidrule(lr){6-7}
\cmidrule(lr){8-9}
\cmidrule(lr){10-11}
\cmidrule(lr){12-13}

\multicolumn{1}{c}{\footnotesize{ID}} & \multicolumn{2}{c}{\footnotesize{J2000}}
& \footnotesize{1.62} & \footnotesize{2.50}
& \footnotesize{1.62} & \footnotesize{2.50}
& \footnotesize{1.62} & \footnotesize{2.50}
& \footnotesize{1.62} & \footnotesize{2.50}
& \footnotesize{1.62} & \footnotesize{2.50}
& \\

& \footnotesize{(deg)} & \footnotesize{(deg)}
& \multicolumn{2}{c}{--}
& \multicolumn{2}{c}{\footnotesize{($\sigma$)}}
& \multicolumn{2}{c}{\footnotesize{(mag)}}
& \multicolumn{2}{c}{\footnotesize{(min)}}
& \multicolumn{2}{c}{\footnotesize{($10^{31}$\,erg)}}
& ($M_{\rm J}$) 
& \footnotesize{(K)}\\

\midrule

55 & 83.818996 & $-5.381567$ & A1  & A2  & 9.49  & 47.45
& 0.029 & 0.066 & 3.41 & 8.19 & 37.8 & 40.6
& $20.2^{+40.5}_{-6.6}$ & $2585^{+271}_{-124}$\\

65 & 83.813563 & $-5.397141$ & A2 & A1 & 197.04 & 181.58
& 0.075 & 0.105 & 3.86 & 8.73 & 117.13 & 65.14
& $49.2^{+13.4}_{-25.7}$ & $2753^{+113}_{-128}$ \\

80 & 83.806919 & $-5.396879$ & A1 & S & 
9.11 & 7.22
& 0.077 & 0.067 & 9.46 & 9.55 & 49.30 & 10.50
& $9.3^{+3.8}_{-2.7}$ & $2294^{+76}_{-131}$ \\

121 & 83.811182 & $-5.377261$ & \ldots & S & \ldots & 3.71
& \ldots & 0.009 & \ldots & 0.59 & \ldots & 6.92
& $81.5^{+18.0}_{-53.3}$ & $2837^{+113}_{-161}$\\

194 & 83.819828 & $-5.366283$ & \ldots & A1 & \ldots & 8.53
& \ldots & 0.015 & \ldots & 1.32 & \ldots & 2.13
& $19.7^{+7.8}_{-10.8}$ & $2495^{+324}_{-53}$\\

196 & 83.821359 & $-5.369988$ & \ldots & S & \ldots & 6.00
& \ldots & 0.029 & \ldots & 2.85 & \ldots & 25.39
& $35.3^{+100.5}_{-9.6}$ & $2736^{+275}_{-104}$\\

197$^\dagger$ & 83.819881 & $-5.369905$ & \ldots & S & \ldots & 2.95
& \ldots & 0.010 & \ldots & 1.11 & \ldots & 11.61
& $39.6^{+24.1}_{-23.4}$ & $2755^{+111}_{-242}$\\

246a & 83.833354 & $-5.391344$ & \ldots & A1 & \ldots & 7.73
& \ldots & 0.018 & \ldots & 0.49 & \ldots & 1.19
& $21.2^{+8.3}_{-10.7}$ & $2599^{+89}_{-229}$\\

246b & 83.833354 & $-5.391344$ & \ldots & S & \ldots & 8.29
& \ldots & 0.010 & \ldots & 0.39 & \ldots & 0.94
& $21.2^{+8.3}_{-10.7}$ & $2599^{+89}_{-229}$\\

249 & 83.833897 & $-5.384590$ & \ldots & C & \ldots & 5.83
& \ldots & 0.007 & \ldots & 0.68 & \ldots & 4.51
& $18.9^{+29.7}_{-8.4}$ & $2524^{+284}_{-89}$\\

253a$^\dagger$ & 83.837540 & $-5.364531$
& \ldots & C & \ldots & 1.83
& \ldots & 0.015 & \ldots & 1.94 & \ldots & 3.39
& $13.4^{+5.0}_{-3.6}$ 
& $2452^{+60}_{-41}$ \\

253b$^\dagger$ & 83.837540 & $-5.364531$
& \ldots & S & \ldots & 1.75
& \ldots & 0.029 & \ldots & 3.87 & \ldots & 6.75
& $13.4^{+5.0}_{-3.6}$ 
& $2452^{+60}_{-41}$ \\

265$^\dagger$ & 83.826239 & $-5.363724$
& \ldots & C & \ldots & 2.29
& \ldots & 0.006 & \ldots & 0.99 & \ldots & 2.73
& $17.5^{+6.7}_{-4.1}$ 
& $2536^{+77}_{-79}$\\

\bottomrule
\end{tabular*}

\begin{tablenotes}
\footnotesize

\item [\textdagger] Uncertain if variability is a flare.

\item []
\textit{Note.} Coordinates are adopted from GTO~\#1256.
Ellipses denote missing F162M coverage. The two peaks on
STORM~246 and STORM~253 are listed separately.

\end{tablenotes}

\end{threeparttable}
\end{table*}

\subsection{Archival Data and Centroid Matching}

\par
\begin{figure}[h!]
    \centering
    \includegraphics[width=0.9\linewidth]{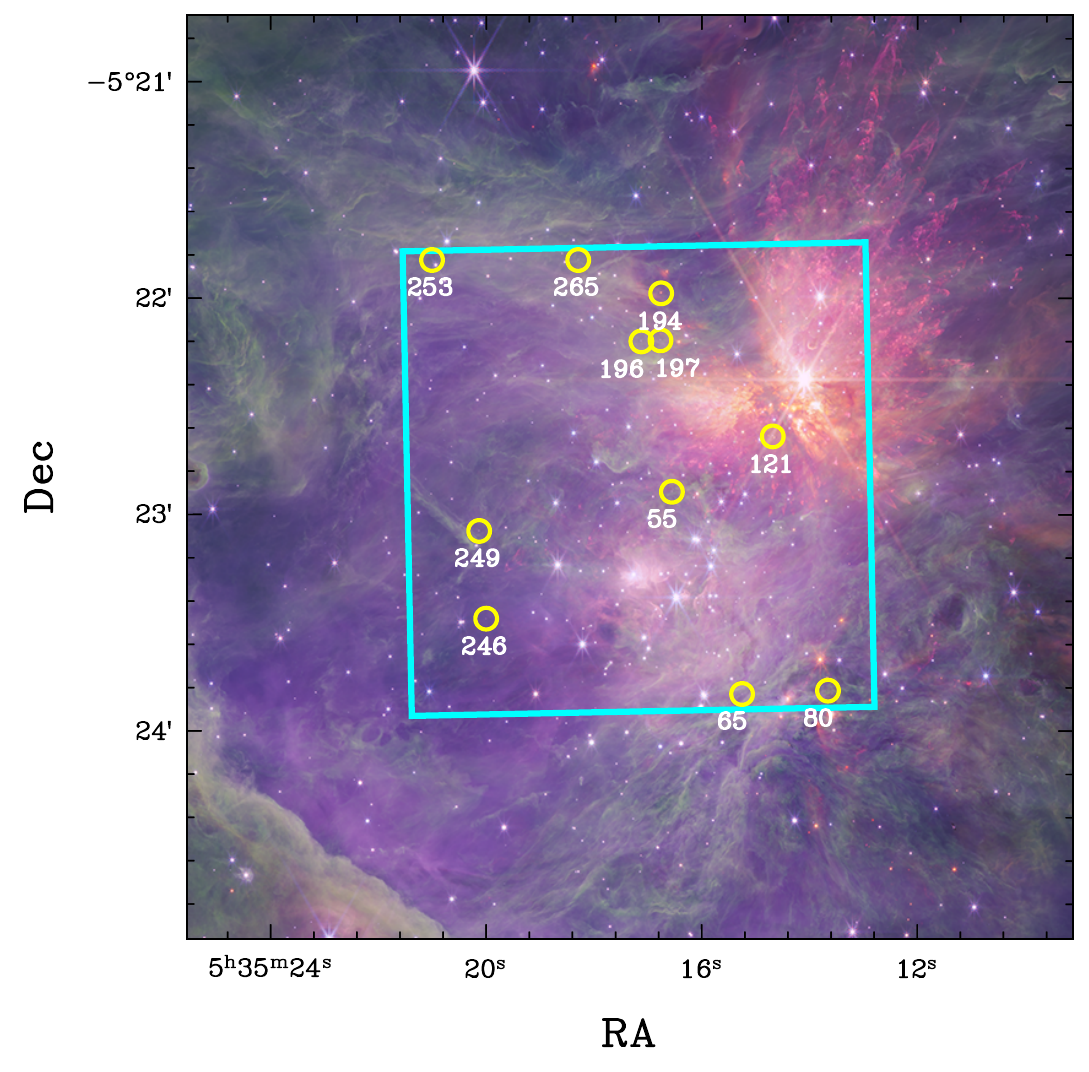}
    \caption{Locations of the flaring STORM sources in the ONC (yellow circles, 3\,\arcsec\ radius), overlaid on a composite of six long-wavelength NIRCam filters from GTO~\#1256. The footprint of the NIRCam detector is shown in cyan. (Credit: NASA, ESA, CSA. Science leads and image processing: M.~McCaughrean, S.~Pearson.)}
    \label{fig:locations}
\end{figure}

 Source coordinates from GO~\#8155 were offset from the true coordinates by about one arcsecond \citep[see][]{Limbach2026}, so to identify potential archival counterparts, we used the GTO~\#1256 coordinates. We cross-matched our sources against the SIMBAD database \citep{Wenger2000A&AS}, \textit{Gaia} DR3 \citep[optical;][]{GaiaCollaboration2023A&A}, and the Hubble Space Telescope Treasury Program on the ONC \citep[optical to ultraviolet;][]{Robberto2013ApJS}. The locations of our sources and the NIRCam footprint in the ONC are shown in Figure \ref{fig:locations}.

\begin{deluxetable*}{l l c c l}
\tabletypesize{\footnotesize}
\tablecaption{Nearest centroid match with observations from prior catalogs. Columns list the F250M STORM ID, the nearest archival match ID, the centroid offset, the SIMBAD object designation of the nearest ID, and other archival IDs within 1\arcsec. Designations include young stellar object (YSO), young stellar object candidate (YSC), low-mass star (LMS), and X-ray source (XRS), the first three of which also encompass substellar objects. \label{tab:matches}}
\tablehead{
\colhead{STORM ID} & \colhead{Nearest archival ID} & \colhead{Centroid offset} & \colhead{Type} & \colhead{Other archival IDs within 1\arcsec} \\
\colhead{} & \colhead{} & \colhead{(arcsec)} & \colhead{} & \colhead{}
}
\startdata
55 & MLLA 519 & 0.29 & YSO & \nodata \\
65 & MLLA 297$^{\dag\ddag}$ & 0.12 & LMS & \nodata \\
80 & L2024 ONC J083.80689-05.39687 & 0.09 & YSC & \nodata \\
121 & MLLA 572A & 0.53 & YSO & \nodata \\
194 & COUP 824 & 0.18 & XRS & \nodata \\
196 & MLLA 683$^\ddag$ & 0.16 & YSC & LRY2000 189, SCB99 167\\
197 & MLLA 684$^\ddag$ & 0.13 & LMS & LRY2000 171 \\
246 & MLLA 373$^\ddag$ & 0.08 & LMS & \nodata \\
249 & MLLA 475$^\ddag$ & 0.08 & YSC & LRY2000 286 \\
253 & MLLA 749$^\ddag$ & 0.11 & YSC & \nodata \\
265 & MLLA 760$^\ddag$ & 0.10 & LMS & \nodata \\
\enddata
\tablenotetext{\dag}{Has corresponding COUP ID.}
\tablenotetext{\ddag}{Has corresponding L2024 ID.}
\end{deluxetable*}

\section{Results}\label{sec:results}

\subsection{Modeling Results}

\par
\begin{figure}[htbp]
\centering
\gridline{\fig{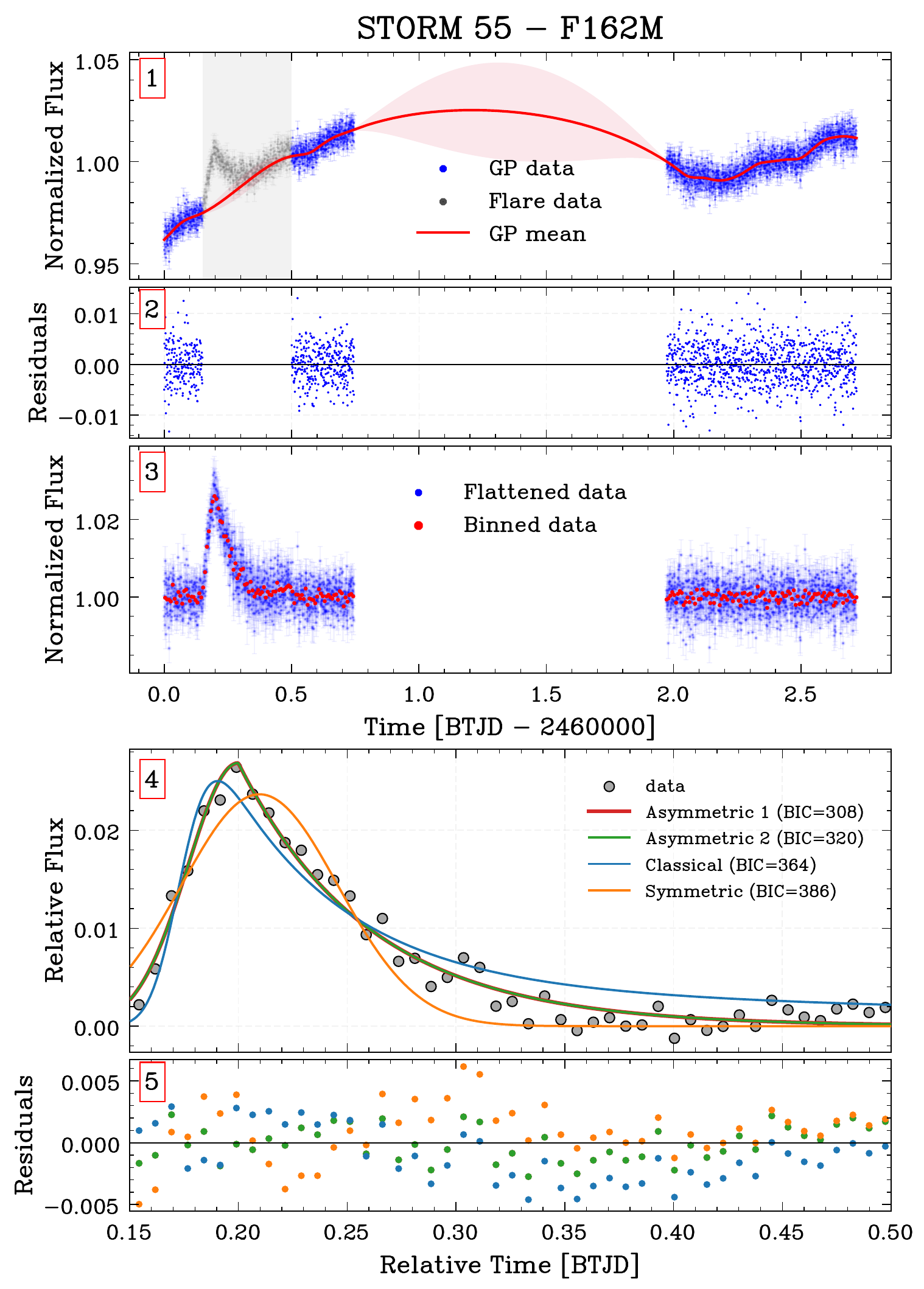}{0.87\linewidth}{}}
\vspace{-0.9cm}
\gridline{\fig{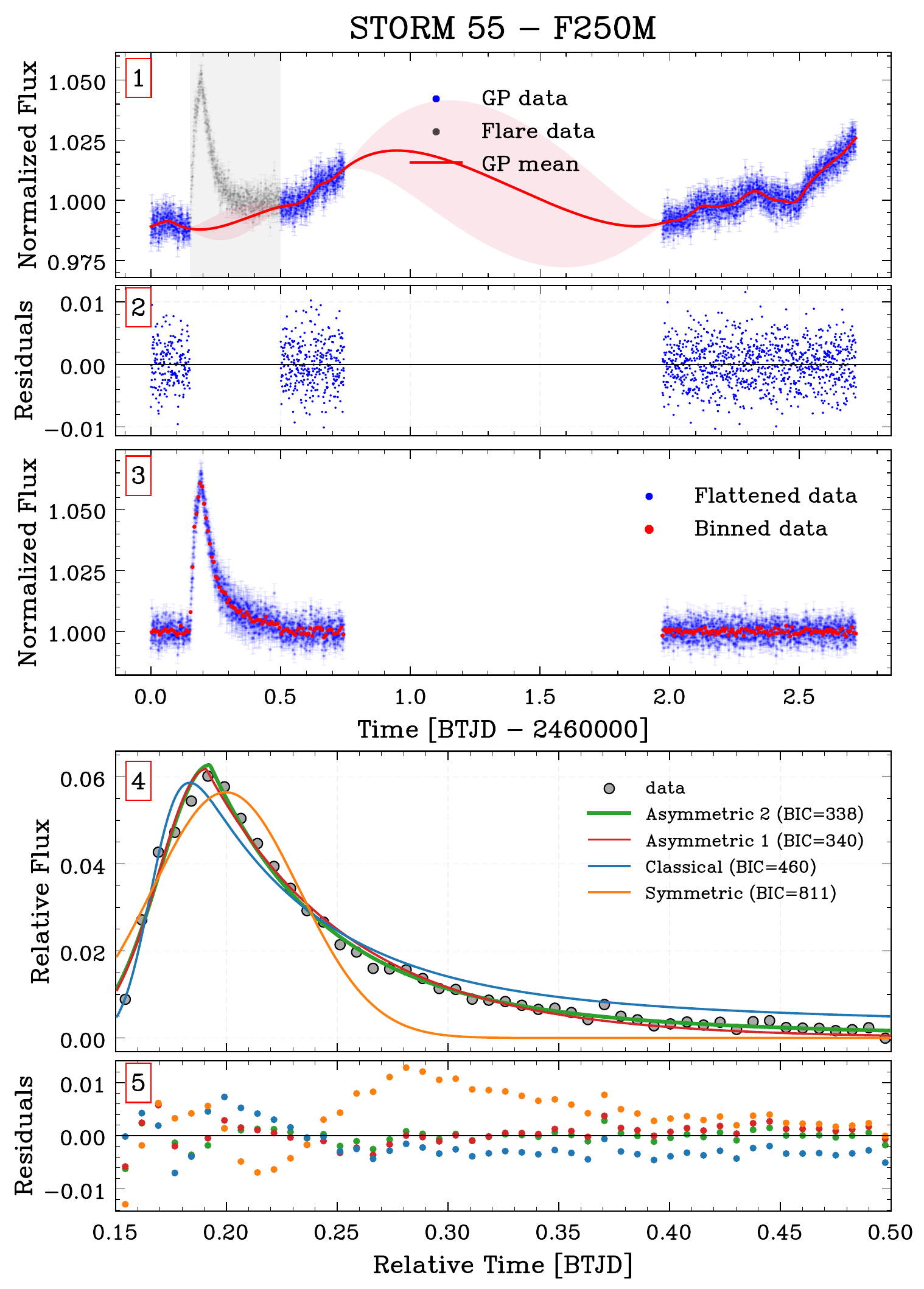}{0.87\linewidth}{}}
\caption{Flare-fitting analysis for STORM\,55 in both bands. Top to bottom in each panel: (1) raw light curve with GP regression, (2) GP residuals, (3) flattened light curve with binned points (red), (4) four flare models fit to unbinned data, with the binned data plotted for easier visualization, and (5) model residuals.}
\label{fig:analysis_a}
\end{figure}

 With only 36\,hr of observations, we identified \totalobjects{} flare candidate sources. 
Table~\ref{tab:bursters} summarizes the measured properties of the flares, including the STORM ID, coordinates, flare significance, flare amplitude, ED, flare energy, and host mass (from \citealt{Limbach2026}). The two flare candidate peaks in STORM\,246 and STORM\,253 are listed separately as ``a'' and ``b''. Figure~\ref{fig:analysis_a} illustrates the complete light curve flattening and flare-modeling procedure, and the results for the remaining light curves are in the Appendix. When we are fitting our GP models it is possible that the renormalization of light curves between visits (see Section \ref{modelingFlares}) slightly biases the GP. However, no flares occur at the beginning or end of a light curve, so this effect should be negligible.

The asymmetric models with single and double-exponential decay are labeled ``Asymmetric 1'' and ``Asymmetric 2'', respectively. Symmetric provided the lowest BIC for six of the light curves, Asymmetric 1 for five, Classical for three, and Asymmetric 2 for two. For nine of the models, the $\Delta$BIC between the top two models was $<10$, indicating that the flare candidate did not strongly favor one morphology.

\par From the archival photometry parameter derivations \citep{Limbach2026}, the inferred host masses span $9.3^{+3.8}_{-2.7}$ to $81.5^{+18.0}_{-53.3}\,M_\mathrm{J}$, planetary to low-mass stellar, with effective temperatures spanning ${\sim}$2300 to 2800\,K. 
Five of the \totalobjects{} objects (STORMs 55, 65, 196, 197, and 265) have nominal masses in the brown dwarf range, 13--80\,$M_\mathrm{J}$ \citep{Burrows1997ApJ}. Four of the \totalobjects{} objects (STORMs 194, 246, 249, and 253) have mass estimates whose uncertainties straddle the $13\,M_\mathrm{J}$ PMO-BD boundary, leaving their mass classifications ambiguous. At 81.5 $M_\mathrm{J}$, STORM\,121 has the highest nominal mass, and its uncertainties straddle the $80\,M_\mathrm{J}$ BD-star boundary. STORM\,80 has the lowest nominal mass, $9.3\,M_\mathrm{J}$, with an allowed range of $6.6-13.1\,M_\mathrm{J}$, making it likely planetary-mass, with only a small probability of lying above the PMO-BD boundary. 

\par The flares span more than an order of magnitude in amplitude, ED, and energy. Flare amplitudes range from 0.006 to 0.105\,mag, with the highest amplitude observed for STORM\,65. EDs range from 0.39 to 9.55\,min. The inferred in-band flare energies span approximately $10^{30}-10^{33}$\,erg, comparable to those of white-light flares observed on GJ\,1243 \citep{davenport2014}. The highest 1.62-\micron\ filter energy of $1.17\times10^{33}$\,erg was observed on STORM\,65, qualifying it as a superflare \citep{2000ApJ...529.1026S,Paudel2020MNRAS}.
To our knowledge, this is the lowest mass host with a known superflare to date.

\subsection{Dual-band Comparisons}

\par For two of our three dual-band sources, the flare appears more energetic in 1.62\,\mum\ than in 2.50\,\mum. 
This behavior is seen in stellar flares, as their flare emission is hotter than the underlying photosphere and peaks at shorter wavelengths, so we expect the 1.62\,\mum\ band to carry the greater energy. However, in STORM\,55, the flare appears more energetic at 2.50\,\mum\ by a factor of 1.07, and we discuss plausible causes in the next section. 

\par
\begin{figure}
\centering
    \includegraphics[scale=0.5]{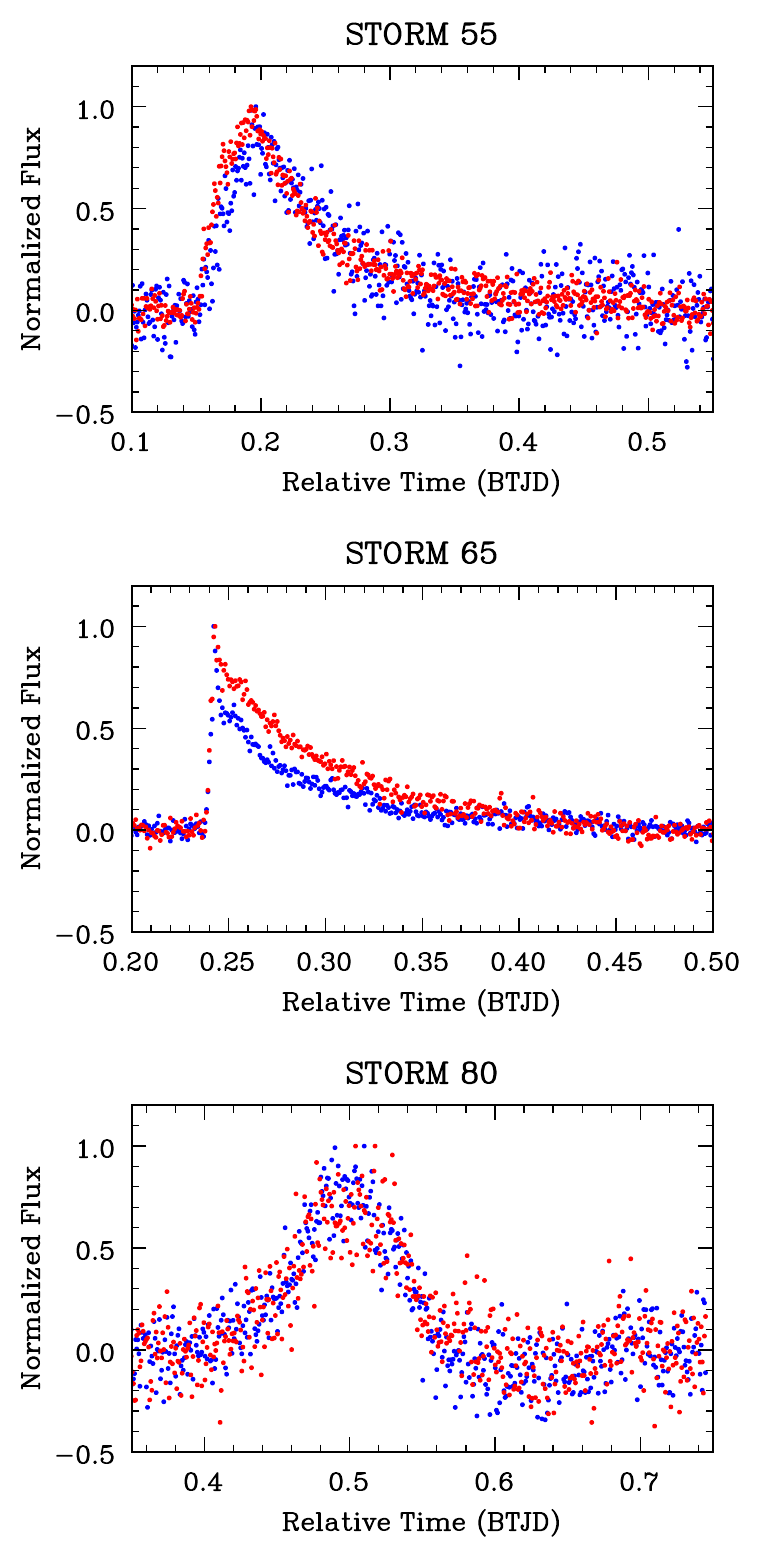}
\caption{Dual-band light curves for the three flares with F162M coverage (STORM\,55, 65, and 80), after GP flattening and normalization to a peak flux of unity. A 10$\times$ binning is overlaid. Normalizing to a common amplitude lets the flare morphology be compared directly between bandpasses: F162M (1.62\,\mum) is shown in blue and F250M (2.50\,\mum) in red. In STORM\,65, the shorter-wavelength flare declines more rapidly, i.e.\ has the shorter FWHM.}
\label{fig:compare_bands}
\end{figure}

 To compare the flare morphology between bands, we normalized the two light curves to a common amplitude and compared decay timescales (Figure~\ref{fig:compare_bands}), following the NIR stellar flare analysis of \citet{Howard2023ApJ}. In STORM\,65, the shorter-wavelength (1.62\,\mum) flare has the shorter FWHM, so the longer-wavelength flare decays more slowly, which is consistent with \citet{Howard2023ApJ}, who found a shallower post-peak decline for their objects in this longer wavelength range than in their optical (TESS) counterparts. The other two do not differ significantly in FWHM.

\subsection{Archival Counterparts}

\par We list the archival observations within 1\arcsec{} of our flares' centroids in Table~\ref{tab:matches}, with coincident IDs marked. All of our sources are within 0.6\arcsec{} of an observation from the MLLA \citep[][NIR]{mlla2002}, L2024 \citep[][NIR]{luhman2024}, or COUP \citep[][X-ray]{Getman2005} catalogs. None had a nearby observation in the \textit{Gaia} DR3 or the Orion Hubble Treasury. Centroid offsets are greater than what would be predicted by the proper motion of the ONC, either due to real source distinction or resolution limits, so we cannot confirm that the archival IDs listed are matches. 

\par STORM\,80 has the lowest mass and the longest ED in both bands, indicating that its flare has the highest total strength relative to its quiescent flux, an intriguing result for what is potentially the first detection of a flare on a PMO. The centroid positioning and NIRCam observation support the identification of STORM\,80 as L2024 ONC J083.80689-05.39687.

\par We also highlight that STORM\,65, our highest-amplitude flaring object, may match COUP\,691, an X-ray-bright source whose 2D projection appears to coincide with the Herbig-Haro jet 203 \citep{odell2015}. 
We draw no conclusions from this coincidence but note it to underscore the complexity of ONC's environment when examining sources in isolation.

\section{Discussion}\label{sec:discussion}
\subsection{Interpretations}\label{interps}
\par The sharp rise and exponential decay of our classical and asymmetric-modeled flares is consistent with photospheric magnetic reconnection, when the object's magnetic field lines suddenly realign and release energy. 

In young star-forming regions, accretion of disk material can also cause an object to brighten suddenly \citep[e.g.,][]{Kospal2011,Wolf2024}. Given the ONC's young age, these substellar objects most likely retain disks and are still accreting material. Six of our 16 light curves were best modeled by a symmetric shape, which was described as a characteristic of accretion bursts in CSI\,2264, a multi-wavelength survey of disk-bearing YSOs \citep{Cody2014AJ}. However, typical magnetic flares occur on timescales of minutes while accretion bursts are much longer, lasting for days on young stars \citep{Cody2017ApJ} up to months on one observed $5-10 M_\text{J}$ PMO \citep{Almendros-Abad2025ApJL}. Due to our short timescales and inconclusive $\mathrm{BIC}$ differences, we cannot rule out magnetic origins for our candidate flares based on symmetry. 

\par The flare on STORM\,55 exhibits unusual spectral behavior of likely being redder than the quiescent source, setting it apart from flares observed in higher-mass stars and brown dwarfs. 
We propose three explanations for the red spectrum of a magnetic-reconnection flare: (1) intrinsically hot flare emission that is rapidly reprocessed by a dusty envelope, (2) energy release at a magnetically coupled source-disk interface, or (3) flaring between the source and an edge-on disk. In the first scenario, if the dusty envelope is optically thick at the flare's natural wavelength, then the absorption of short wavelengths by the dust may redden the flare. In the second scenario, the charged particles accelerated by the reconnection would heat the disk rather than the central object's photosphere. So long as the flare-heated region is hotter than the disk but colder than the photosphere, the change in the luminosity from the flare would be red. In the third scenario, the disk would redden the flare, but since the disk only covers a small fraction of the source's area, the source is not reddened. Any of these scenarios would provide the first direct insight into magnetic environments and disk-magnetosphere interactions at substellar masses. These explanations are not exhaustive and should only be taken as possibilities.

\subsection{Caveats}
\subsubsection{Occurrence Rates and Sample Biases}\label{Occurrence} 

We detected \totalobjects{} flare candidate hosts in our 252 unsaturated sources. 
The number of flaring sources we identify may be a lower limit for several reasons. 
First, our observations were relatively short, consisting of two 18-hour windows separated by a large temporal gap, so they miss any flares occurring between or outside these windows. Longer observations are needed to obtain the total fraction of sources that are flaring and to confirm that the marginally detected flare candidates are indeed flaring sources.
Second, we exclude saturated sources, for which flares cannot be reliably separated from systematic artifacts.
Since the brightest, least-extincted objects are the ones that saturate, this removes 231 sources outright, approximately half of the population. A large number of these sources are brown dwarfs, since unextincted sources as low mass as $20-30\,M_{\rm J}$ can saturate. 
Third, the number of flaring sources could be underestimated because, as discussed in \citet{Limbach2026}, as many as ${\sim}$100 of the light curves may actually correspond to dust clumps rather than sources. 

Our current measurement could also be an overestimate: some of our candidate flaring events are near the confusion limit with variability, e.g., morphologically degenerate with transits \citep{Mikayla}, or are extremely low-S/N, non-secure detections that may not actually be flares.

\subsubsection{Photon Counts versus Energy}\label{photsVsE}

Equation~\ref{eq:filter_lum} gives the fraction of the source's energy falling within the F162M or F250M bandpass, whereas the equivalent duration is computed using the fractional increase in photon counts within the filter. When calculating flare energies we assume that the fractional energy within the filter is negligibly different from the fractional photon count. These fractions will differ only if the shapes of the source and flare spectra differ within the band. Since the energy of a photon scales proportional to 1/$\lambda$, in the extreme case where the energy from the source and flare are delta functions within the band with one having the shortest and the other the longest wavelength possible, this results in the maximum possible energy discrepancy which would be ${\sim}$10\%. However, this is extremely unrealistic, and the actual discrepancies will likely be much smaller.

\subsection{Magnetic Field Implications}\label{MagneticFieldImp}

\par If our flares are powered by magnetic reconnection, their energies can be used to estimate the magnetic field strength in the active regions that produced them. Following the starspot framework of \citet{Shibata2013PASJ} and \citet{Notsu2019ApJ}, the magnetic energy available in an active region of volume $V$ and field strength $B$ is
\begin{equation}
E \simeq \varepsilon\,\frac{B^{2}}{8\pi}\,V ,
\end{equation}
where $\varepsilon$ is the efficiency with which stored magnetic energy is radiated as flare emission \citep{Mayfield1985,Pallavicini1990,Toriumi2019}. We use our calculated flare energies $E_\mathrm{flare}$ in Table~\ref{tab:bursters} as $E$. Solving for the field strength gives
\begin{equation}
\label{eq:B_field}
    B \simeq \sqrt{ \frac{8\pi\,E_{\mathrm{flare}}} {\varepsilon\,V} }.
\end{equation}
Following \citet{Shibayama2013} and \citet{Shibata2013PASJ}, we adopt $\varepsilon = 0.1$ and approximate the active-region volume as $V = (A_\mathrm{spot})^{3/2}$. For all sources, we assume $A_\mathrm{spot} = 0.05 \, A_\mathrm{source}$, based on the 5\% asymmetric spot area of AU Mic, a 24\,Myr M dwarf at 9.7\,pc \citep{Waalkes2024ApJ}. 

\begin{figure}[htb!]
    \centering
    \includegraphics[width=0.95\linewidth]{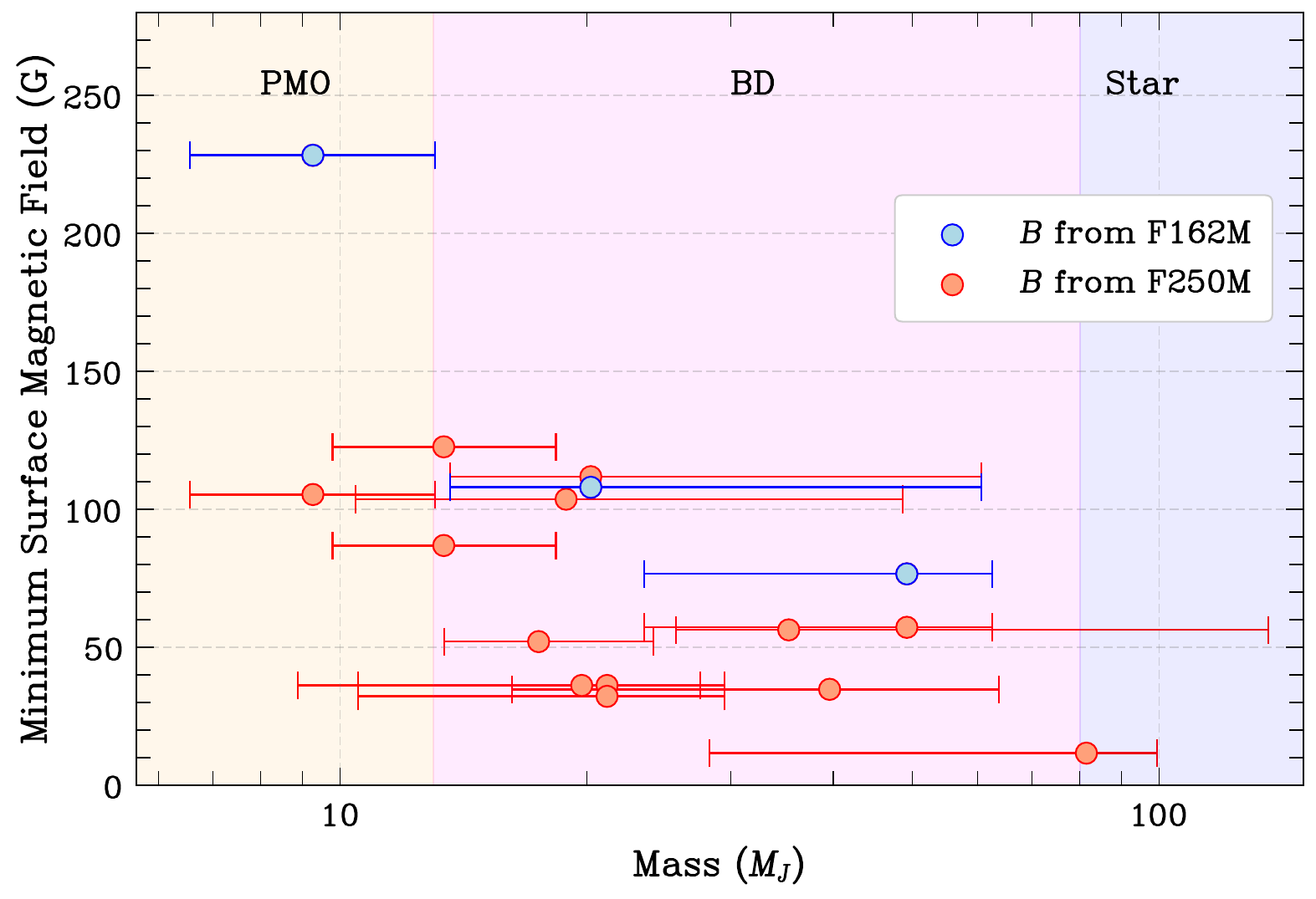}
    \caption{Minimum surface magnetic field strength $B$ (from the 2.50\,\micron\ flare energy) as a function of host mass. The inferred fields cluster between 12 and 228\,G. These are only the minimum magnetic field strengths inferred from the in-band flare energies, assuming that magnetic reconnection occurs in the object’s photosphere. If instead reconnection occurs at the object–disk interface, the inferred magnetic field strengths would be significantly lower. We note there is a possible marginal trend visible toward increasing magnetic field strength with decreasing mass. However, this is likely an observational selection bias (as discussed in the text) and, notably, is not the trend one would expect. The background colors span the mass ranges for PMOs, BDs, and stars.}
    \label{fig:min_b}
\end{figure}

The resulting minimum field strengths, ranging from 12--228\,G, are listed in Table~\ref{tab:magnetic_field} and are plotted as a function of mass in Figure~\ref{fig:min_b}. In the figure, a possible marginal trend is visible, showing increasing inferred magnetic field strength with decreasing host mass. However, we strongly caution against interpreting this as a physical trend, even if the flare candidates are all real flares, as this trend can be instead explained by a mass-dependent selection effect in our observations: PMOs generally need to have little extinction for their flares to be detectable at sufficient signal-to-noise in the light curves, whereas the highest-mass BDs generally enter our unsaturated sample only if they are substantially extincted. Therefore, host mass and extinction are strongly covariant within our flare sample. If the observed flare emission from the more highly extincted sources is preferentially attenuated/scattered or diluted by circumsubstellar emission, the measured flare energies (and thus their inferred magnetic field strengths) could be systematically underestimated with increasing host mass. There are also large uncertainties on the measured host masses themselves. Given these selection effects and the small sample size, we do not find the (already marginal) apparent trend physically meaningful.
We also emphasize that our energy $E_\mathrm{flare}$ in Equation~\ref{eq:B_field} is in a single bandpass, so the majority of the flare's total energy and therefore magnetic field is likely not accounted for. 

Our magnetic field estimates assume that reconnection occurs in a compact region on the source and that the adopted active-region volume is therefore appropriate. If instead a flare originates in an extended magnetic structure connecting the source to its disk, the substantially larger reconnection volume $V$ would lower the inferred characteristic field strength, potentially by 1-2 orders of magnitude. This geometric uncertainty is a recognized limitation of flare-based magnetic field estimates for young stars \citep{Favata2005ApJS}. 

\begin{deluxetable}{lrr}
\label{tab:magnetic_field}
\tablecaption{Minimum magnetic field $B$ calculated with Equation~\ref{eq:B_field}, assuming the flare occurs in the substellar object's photosphere. The values are minima because we use only the in-band flare energy. If magnetic reconnection with the disk is causing the flare, the volume is much larger and the values presented here for the magnetic fields are overestimates.}
\tablehead{
\colhead{STORM ID} &
\colhead{$B_\mathrm{1.62}$} &
\colhead{$B_\mathrm{2.50}$}\\
\colhead{} &
\colhead{(G)} &
\colhead{(G)}
}
\startdata
55 & 108 & 112\\
65 & 77 & 57 \\
80 & 228 & 105 \\
121 & \ldots & 12 \\
194 & \ldots & 36 \\
196 & \ldots & 56 \\
197 & \ldots & 35 \\
246a & \ldots & 36 \\
246b & \ldots & 32 \\
249 & \ldots & 104 \\
253a & \ldots & 87 \\
253b & \ldots & 123 \\
265 & \ldots & 52 \\
\enddata
\end{deluxetable}

\subsection{Future Work}

\par Our survey had several additional limitations that prevented a robust estimate of the flare occurrence rate (see Section~\ref{Occurrence}). Nevertheless, recovering \totalobjects{} flare candidate hosts in 36\,hrs of observations suggests that flaring may be relatively common at 1\,Myr all the way down into the planetary-mass regime. A substantially longer monitoring campaign is needed to determine robust occurrence rates. 
Long baseline time-monitoring of star-forming regions \citep{Limbach2023PASP,Soares-Furtado2024arXiv} with the Nancy Grace Roman Space Telescope could yield robust flare statistics, including (if band switching were implemented for the survey) the first multi-wavelength FFDs for substellar objects, analogous to those \citet{Vasilyev2026ApJL} constructed for TRAPPIST-1 with JWST and TESS. It would also enable the accurate determination of host rotation rates \citep{Allie} which correlate positively with flare rates as faster rotation produces more magnetic activity \citep{Berdyugina2005LRSP}.

\par A key open question is whether the brightening events we detect arise from magnetic reconnection in the photosphere, magnetic reconnection with the disk, or accretion, given the youth of the region. In the substellar regime, \textit{K2} has observed two superflares on CFHT-BD-Tau\,4, a disk-bearing ${\sim}$67$\,M_\text{J}$ brown dwarf estimated to be ${\sim}$1\,Myr old, making it one of the youngest known flaring substellar objects \citep{paudel2018} prior to this work. These superflares had longer rise times and durations than those of previously observed diskless targets, suggesting a correlation between disk presence and flare morphology. A subsequent study of nine flaring L dwarfs with \textit{K2} found that only two of 11 superflares had longer durations than the shorter CFHT-BD-Tau\,4 superflare \citep{Paudel2020MNRAS}, further supporting the possibility of a correlation. 
The NIR spectra of BDs and planetary mass objects in the ONC led to the detection of Paschen-$\beta$ and Brackett-$\gamma$ lines for six of their 25 objects, suggesting the presence of accreting disks \citep{Manjavacas2025ApJ}. Some disks may be colder than detectable in the NIR, motivating mid-infrared searches with the JWST Mid-Infrared Instrument. 
Establishing which of our flaring sources retain disks would help test the proposed link between disk presence and flare morphology. 
Spectroscopic monitoring could perhaps further characterize the flare emission and help separate intrinsic flare properties from environmental effects in the crowded, dusty ONC.

\section{Conclusion}\label{sec:conclusion}

\par We have presented the first NIR catalog of flaring substellar and planetary-mass objects in the Orion Nebula Cluster, built from dual-band JWST/NIRCam time-series photometry (GO~\#8155). Our main results are:
\begin{itemize}
    \item From a sample of 252 unsaturated sources, we identified a total of \totalflares{} flare candidates on \totalobjects{} objects (however this should not be taken as an occurrence rate; see Section \ref{Occurrence}). Five of these sources (STORMs 55, 65, 80, 194, 246) had flaring events detected with high confidence ($>$7$\sigma$). Conversely, for three other sources (STORMs 197, 253, and 265), the event detection was extremely marginal ($<3\sigma$), and may not be real. The remaining three sources had flaring events with intermediate significances.
    \item The flaring candidate objects spanned the planetary-to-stellar mass range ($9-82\,M_\mathrm{J}$), demonstrating that magnetic flaring may persist to the lowest masses and youngest ages yet probed in the NIR.
    \item We modeled each flare and measured its amplitude, equivalent duration, and energy, adopting host masses, temperatures, and luminosities from SED fits.
    \item The lowest-mass object, STORM\,80, shows the strongest flaring relative to its quiescent level, with the longest ED in both bands. If future spectral work confirms its mass to be $<13\,M_\text{J}$, this unexpected discovery would likely be the first flare ever detected on a planetary-mass object. In hindsight, the presence of flares on extremely young planetary-mass worlds is perhaps not entirely surprising. Specifically, \cite{2010A&A...522A..13R} predicted magnetic fields nearing 1\,kG for young giant planets, which is sufficient magnetic energy to produce flaring activity.
    \item In STORM\,55, one of the three dual-band sources, the flare appears marginally more energetic at 2.50\,\mum\ than at 1.62\,\mum. This anomalously red flare may point to dust reprocessing or energy release at a magnetically coupled source--disk interface.
    \item The flare on STORM\,65 has an energy of $1.17\times10^{33}$\,erg in the F162M band alone and therefore qualifies as a superflare. To our knowledge, STORM\,65 is the lowest-mass host (${\sim}$49\,$M_\text{J}$) observed to have a superflare to date. 
    \item We derive model-dependent minimum magnetic field strengths of $12-228$\,G with some assumptions (including that these values would be lower if the flares arise from object--disk magnetic reconnection rather than photospheric magnetic reconnection), providing rare constraints on magnetic fields in very young substellar objects and extending into the PMO regime, where empirical measurements remain extremely sparse. 
    \item Every source has an archival observation within $1\arcsec$, potentially tying our flares to previously cataloged young stellar, substellar, and X-ray sources.
\end{itemize}
\par These detections extend time-domain studies of magnetic activity into the planetary-mass regime and show that JWST can characterize flares on young substellar objects. 
Longer-baseline monitoring would enable flare-frequency distributions at these masses and clarify how age and disks shape magnetic activity at and below the deuterium-burning limit.

The detection of flares into the planetary mass regime raises intriguing questions about just how far down in mass magnetic flaring can extend during the earliest stages of formation. Young accreting giant planets have been predicted to undergo magnetospheric accretion and produce nonthermal magnetic emission \citep{2011AJ....141...51L}. Could similar magnetic activity produce flares on giant planets while they are still embedded within circumstellar disks? Did the young Jovian system flare while the Galilean moons were forming? Could flare-driven ionization and/or heating have influenced the chemistry and thermal processing of material in Jupiter's circumplanetary disk? Could the same phenomenon extend all the way to proto-terrestrial worlds, which may still be accreting primordial H/He envelopes from the surrounding nebula \citep{Tang2026,Andrew}? Young terrestrial planets may also be capable of generating magnetic fields through early core or magma-ocean dynamos \citep[e.g.,][]{2024PEPI..35607267L}. If so, what ultimately sets the minimum mass---or, perhaps more fundamentally, the magnetic field strength, ionization state, and accretion conditions---required for an object to flare during formation? Perhaps future JWST observations of flares on planetary-mass worlds will help us begin to answer some of these open questions.

\begin{acknowledgments}
We thank Melodie Kao for her input on the development of our magnetic field methodology.

This work is based on observations made with the NASA/ESA/CSA James Webb Space Telescope. The data presented in this paper were obtained from the Mikulski Archive for Space Telescopes (MAST) at the Space Telescope Science Institute. The specific GO~\#8155 observations analyzed can be accessed via \dataset[https://doi.org/10.17909/96w0-ds39]{https://doi.org/10.17909/96w0-ds39}. GTO~\#1256 JWST/NIRCam archival imaging of the ONC was used for supplemental photometry and can be accessed via \dataset[https://doi.org/10.17909/qb1v-fc62]{https://doi.org/10.17909/qb1v-fc62}.  STScI is operated by the Association of Universities for Research in Astronomy, Inc., under NASA contract NAS5-26555. Support to MAST for these data is provided by the NASA Office of Space Science via grant NAG5-7584 and by other grants and contracts. These observations are associated with program GO~\#8155. Support for program GO~\#8155 was provided by NASA through a grant from the Space Telescope Science Institute, which is operated by the Association of Universities for Research in Astronomy, Inc., under NASA contract NAS 5-03127.

This material is based upon work supported by NASA under Award No.~RFP26\_9-0 issued through the Wisconsin Space Grant Consortium. Any opinions, findings, and conclusions or recommendations expressed in this material are those of the author(s) and do not necessarily reflect the views of the National Aeronautics and Space Administration.

Support for this research was provided by the Office of the Vice Chancellor for Research and Graduate Education at the University of Wisconsin--Madison with funding from the Wisconsin Alumni Research Foundation. Resources for this project were provided in part by the Wisconsin Center for Origins Research at the University of Wisconsin--Madison.

M.S.-F. acknowledges support from the Heising-Simons Foundation through grant 2026-6822 (Unsolved Problems in Astrophysics Mentorship Network).
A.G.B.T. acknowledges support from the Fannie and John Hertz Foundation and the University of Michigan's Rackham Merit Fellowship Program.
M.D.F. is supported by an NSF Astronomy and Astrophysics Postdoctoral Fellowship under award AST2303911. 

This research has made use of the VizieR catalog access tool, CDS, Strasbourg, France. The original description of the VizieR service was published in A\&AS 143, 23. This research has also made use of the SIMBAD database, operated at CDS, Strasbourg, France.

\end{acknowledgments}

\facilities{European Space Agency (ESA) \textit{Gaia} Satellite Mission, 
Barbara A. Mikulski Archive for Space Telescopes,
The SAO/NASA Astrophysics Data System,
NASA/European Space Agency (ESA) 6.5m James Webb Space Telescope (JWST) Satellite Mission.
}

\software{
\texttt{matplotlib} \citep{matplotlib},
\texttt{numpy} \citep{Harris:2020}, 
\texttt{pandas} \citep{pandas:2023}, 
\texttt{scipy} \citep{scipy},
\texttt{smplotlib} \citep{smplotlib},
\texttt{h5py} \citep{h5py},
\texttt{tinygp} \citep{tinygp}
}

\appendix
\twocolumngrid

\section{GP+Flare fits}

\begin{figure}
\gridline{\fig{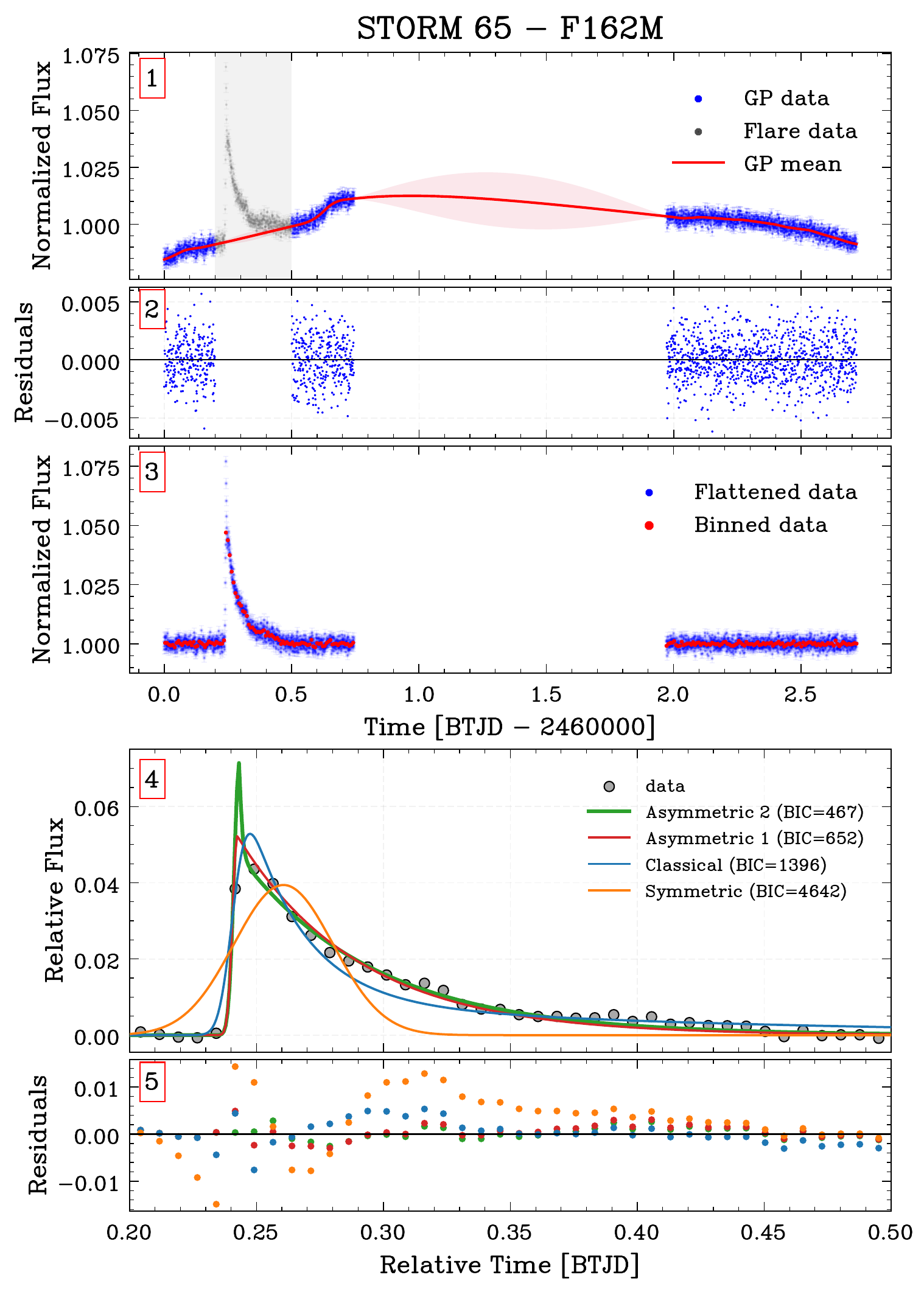}{0.8\linewidth}{}}
\vspace{-0.9cm}
\gridline{\fig{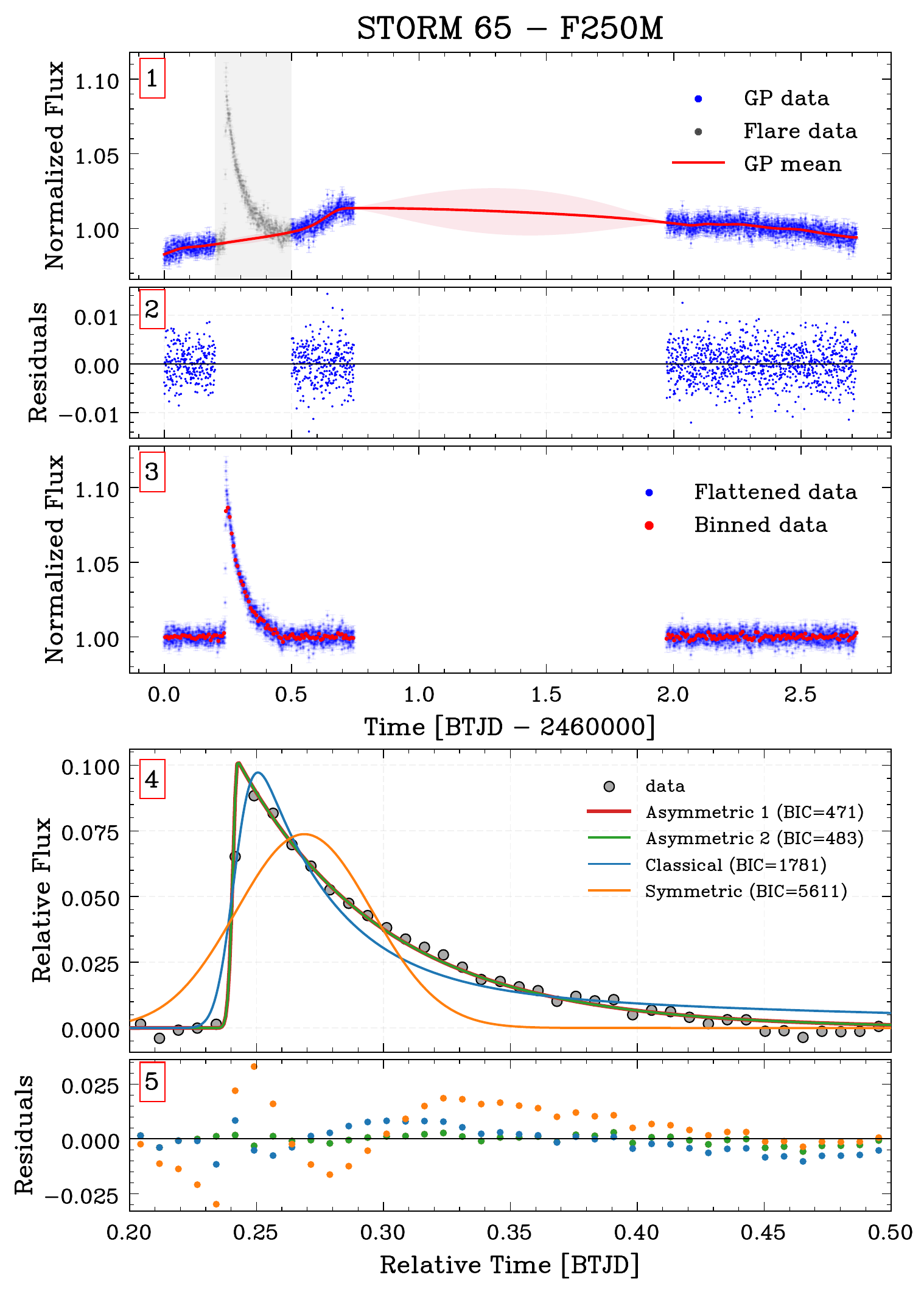}{0.8\linewidth}{}}
\caption{Full analysis for each flare, continued. Panel description from Figure \ref{fig:analysis_a} caption applies.}
\label{fig:analysis_b}
\end{figure}

\begin{figure}[h!]
\gridline{\fig{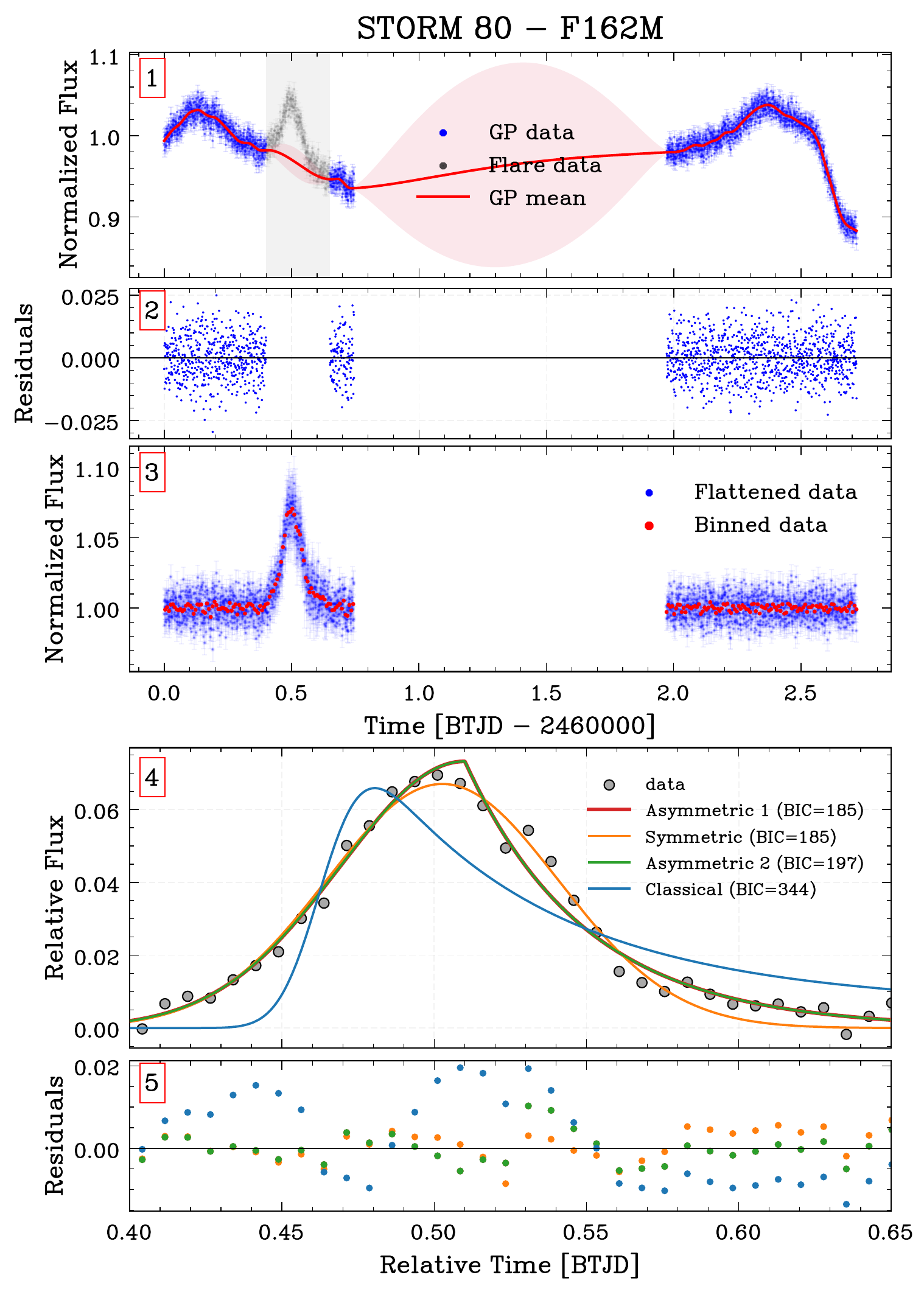}{0.8\linewidth}{}}
\vspace{-0.9cm}
\gridline{\fig{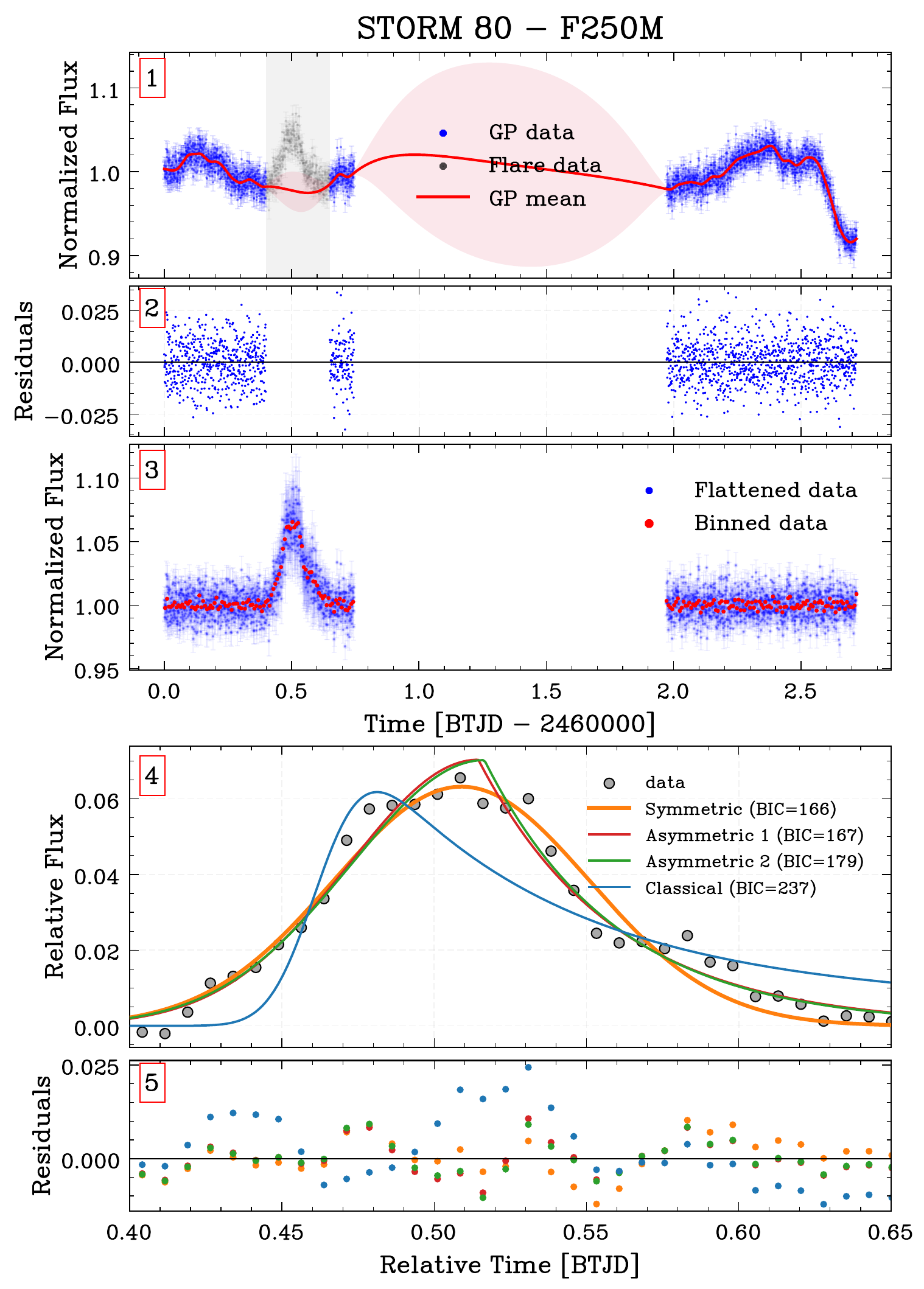}{0.8\linewidth}{}}
\caption{Full analysis for each flare, continued. Panel description from Figure \ref{fig:analysis_a} caption applies.}
\label{fig:analysis_c}
\end{figure}

\begin{figure}
\centering
\gridline{\fig{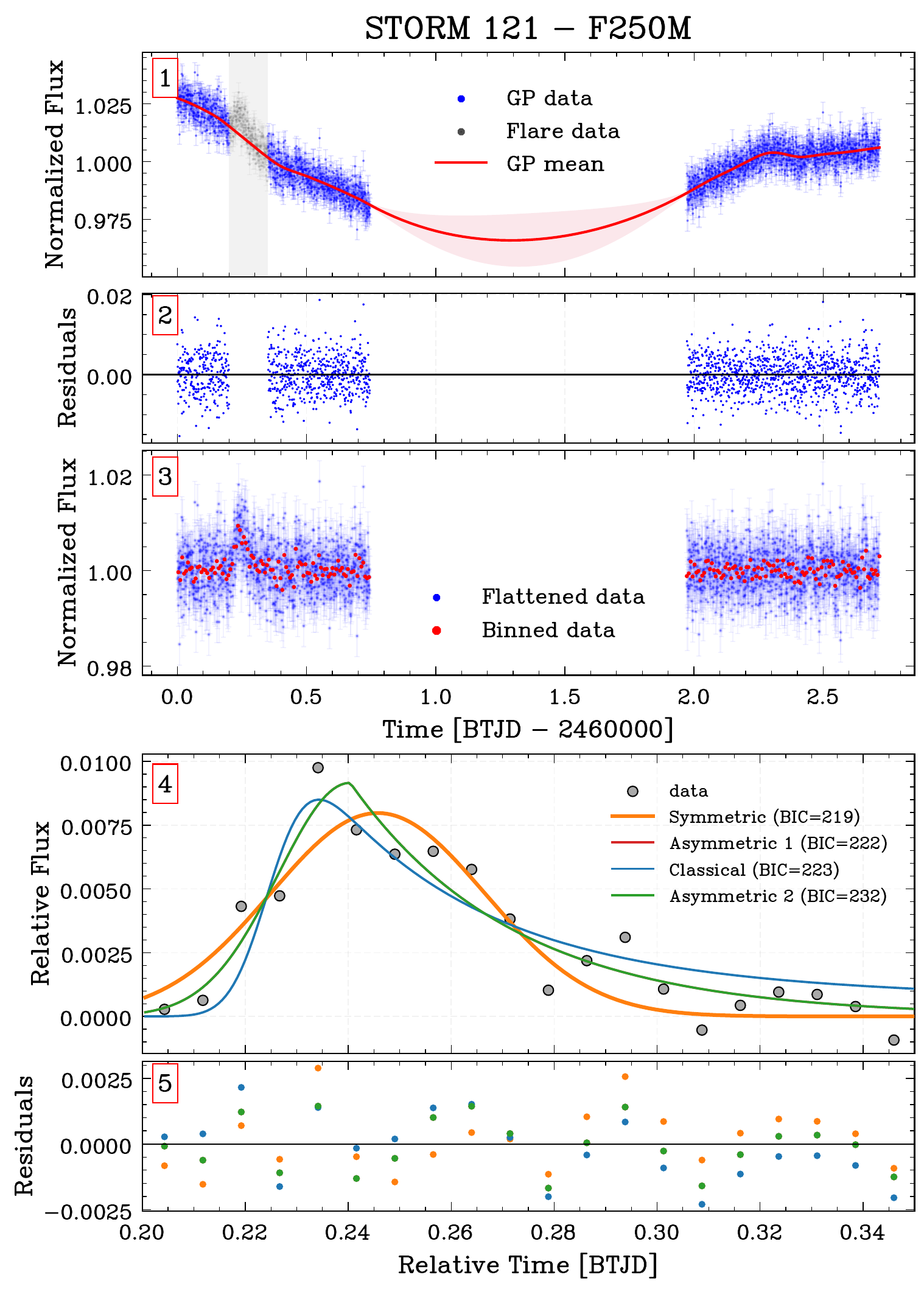}{0.8\linewidth}{}}
\vspace{-0.9cm}
\gridline{\fig{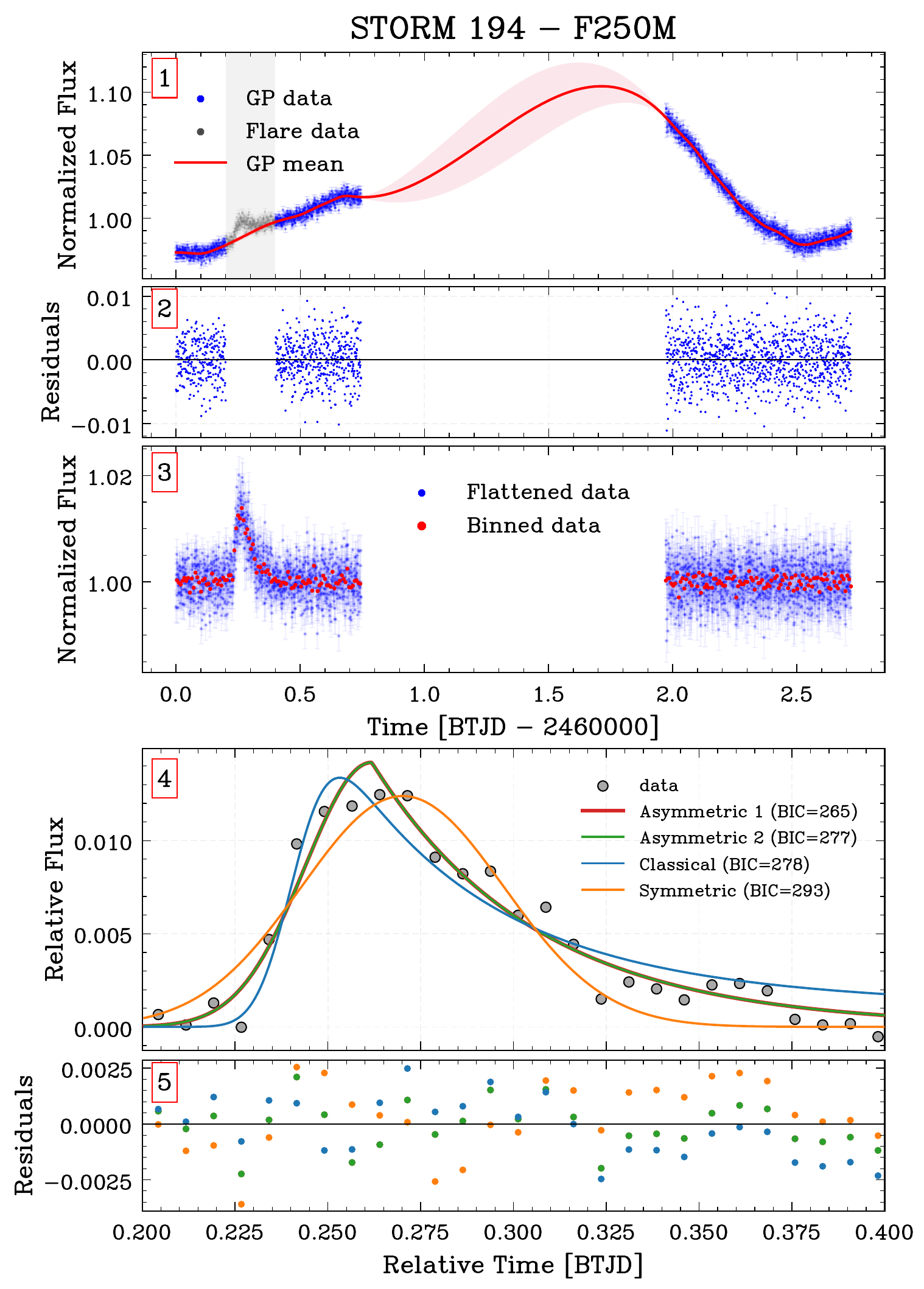}{0.8\linewidth}{}}
\caption{Full analysis for each flare, continued. Panel description from Figure \ref{fig:analysis_a} caption applies.}
\label{fig:analysis_d}
\end{figure}

\begin{figure}
\centering
\gridline{\fig{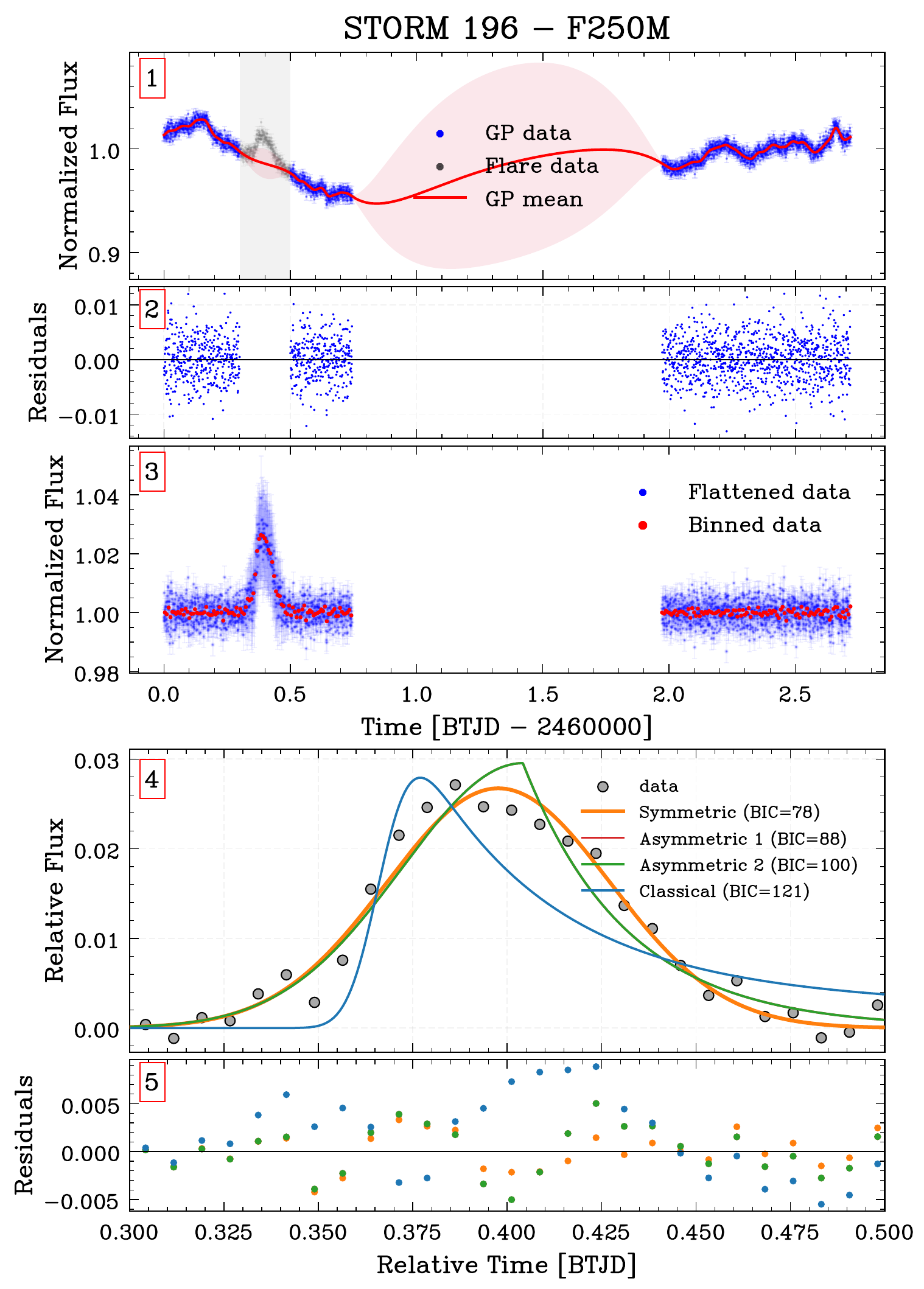}{0.8\linewidth}{}}
\vspace{-0.9cm}
\gridline{\fig{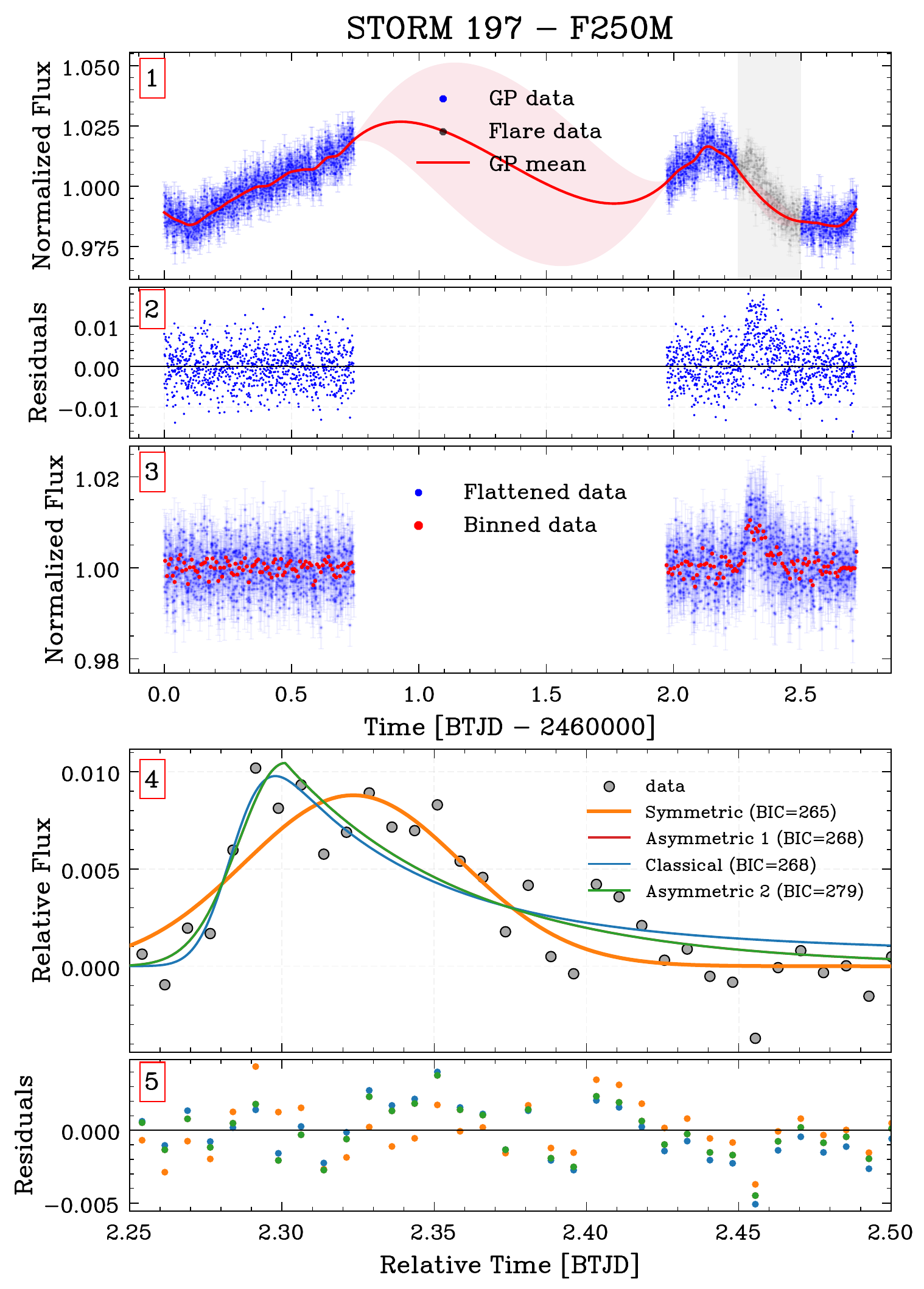}{0.8\linewidth}{}}
\caption{Full analysis for each flare, continued. Panel description from Figure \ref{fig:analysis_a} caption applies.}
\label{fig:analysis_e}
\end{figure}

\begin{figure}
\centering
\gridline{\fig{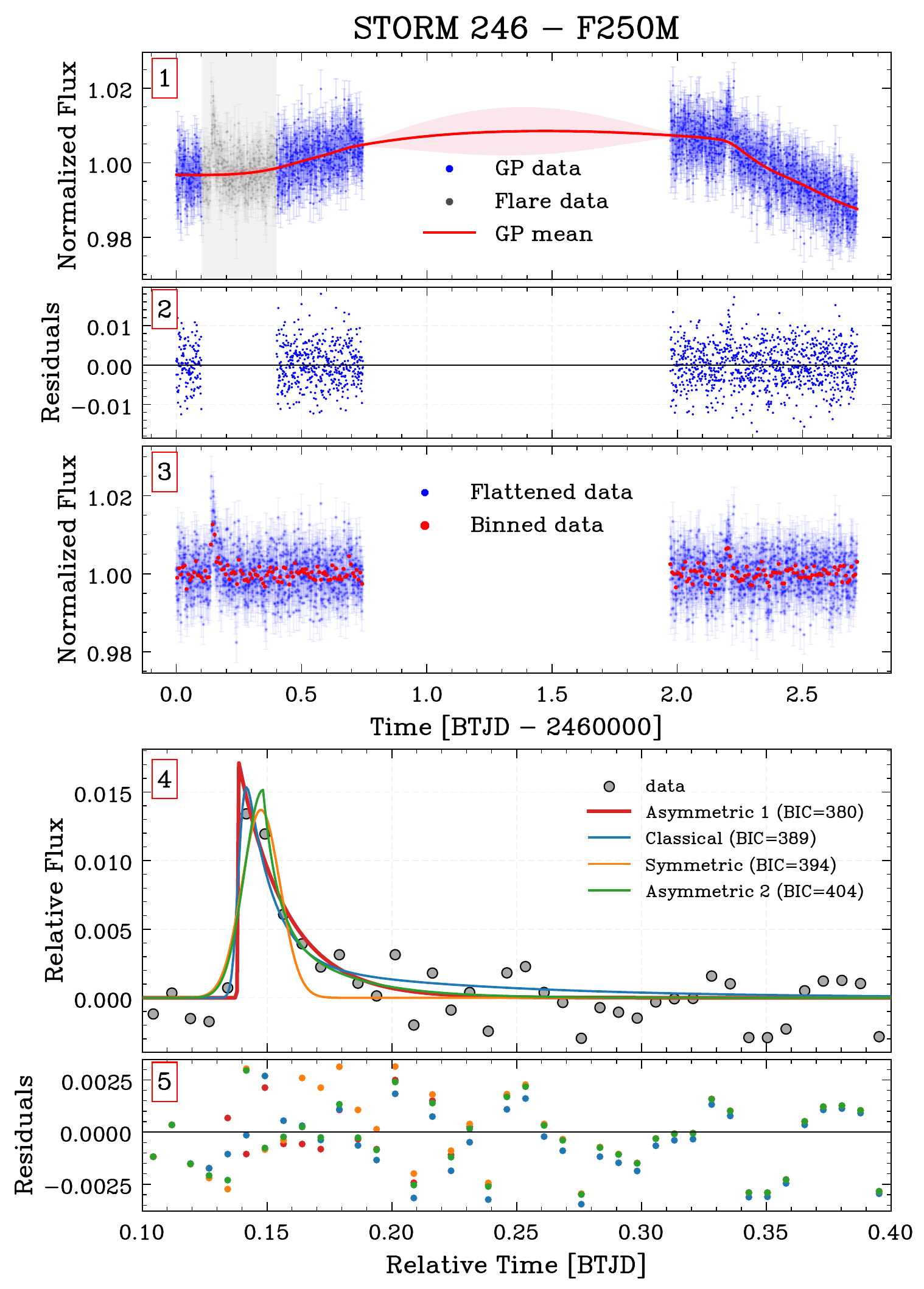}{0.8\linewidth}{}}
\vspace{-0.9cm}
\gridline{\fig{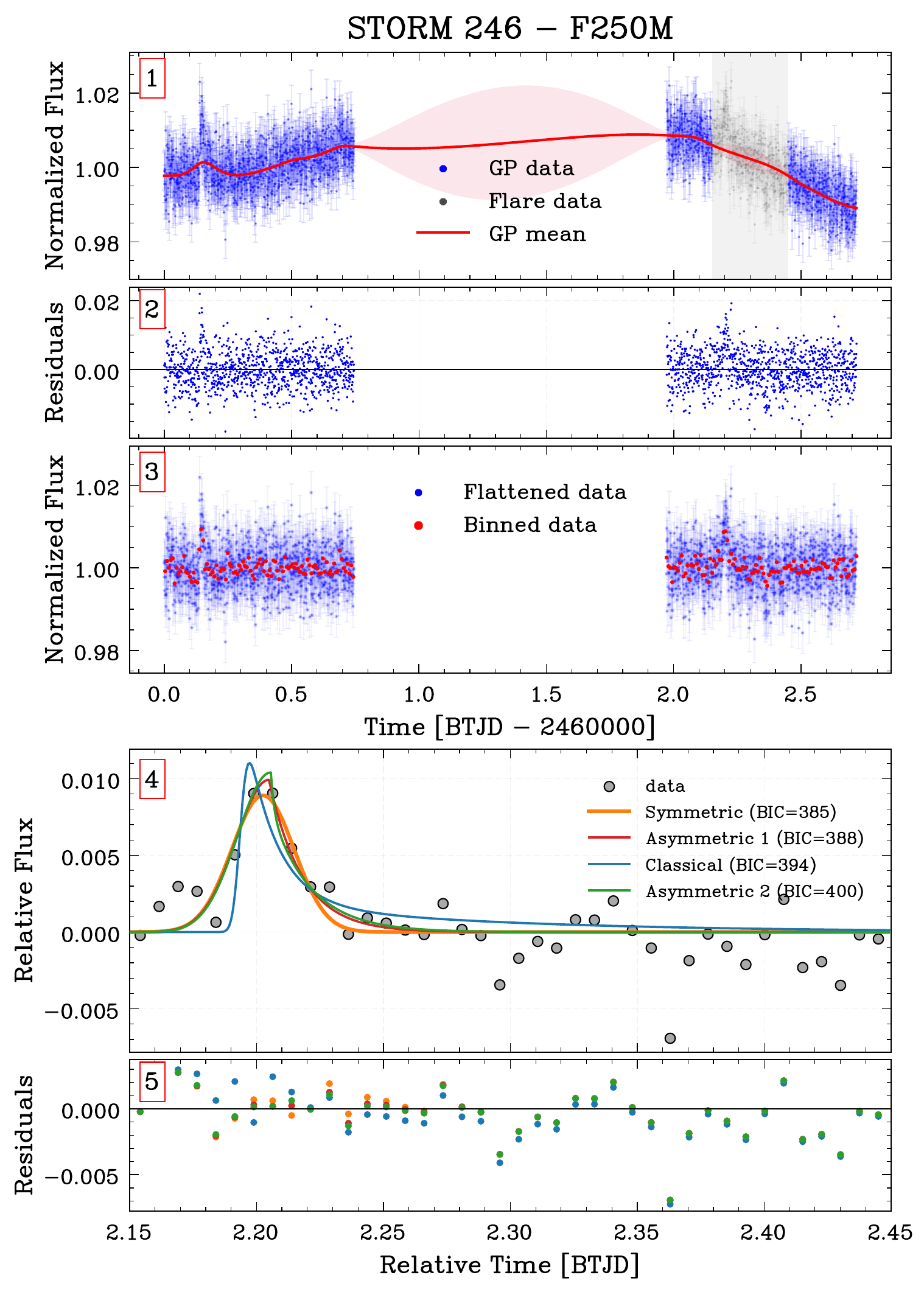}{0.8\linewidth}{}}
\caption{Full analysis for each flare, continued. Panel description from Figure \ref{fig:analysis_a} caption applies.}
\label{fig:analysis_f}
\end{figure}

\begin{figure}
\centering
\gridline{\fig{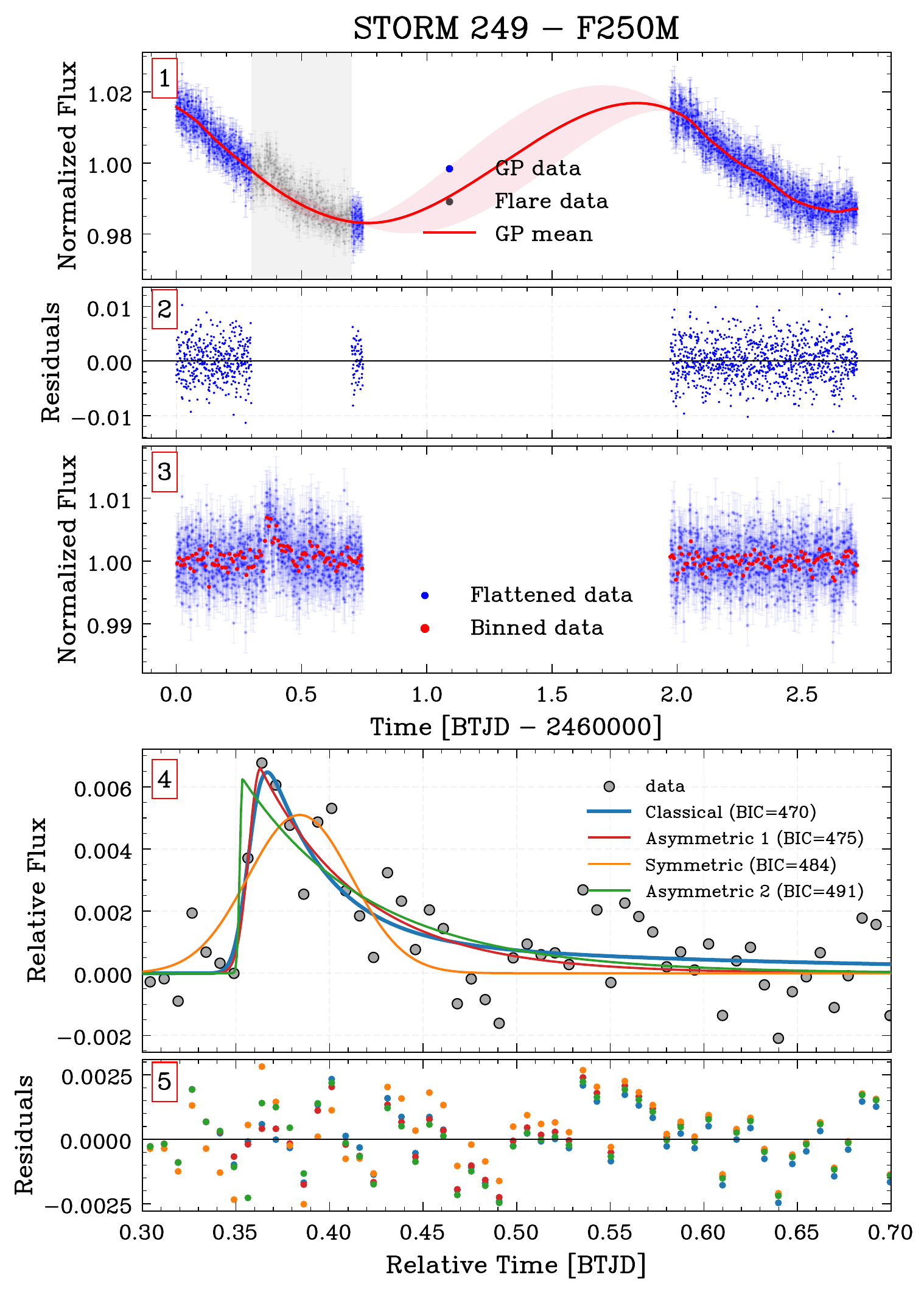}{0.87\linewidth}{}}
\vspace{-0.9cm}
\gridline{\fig{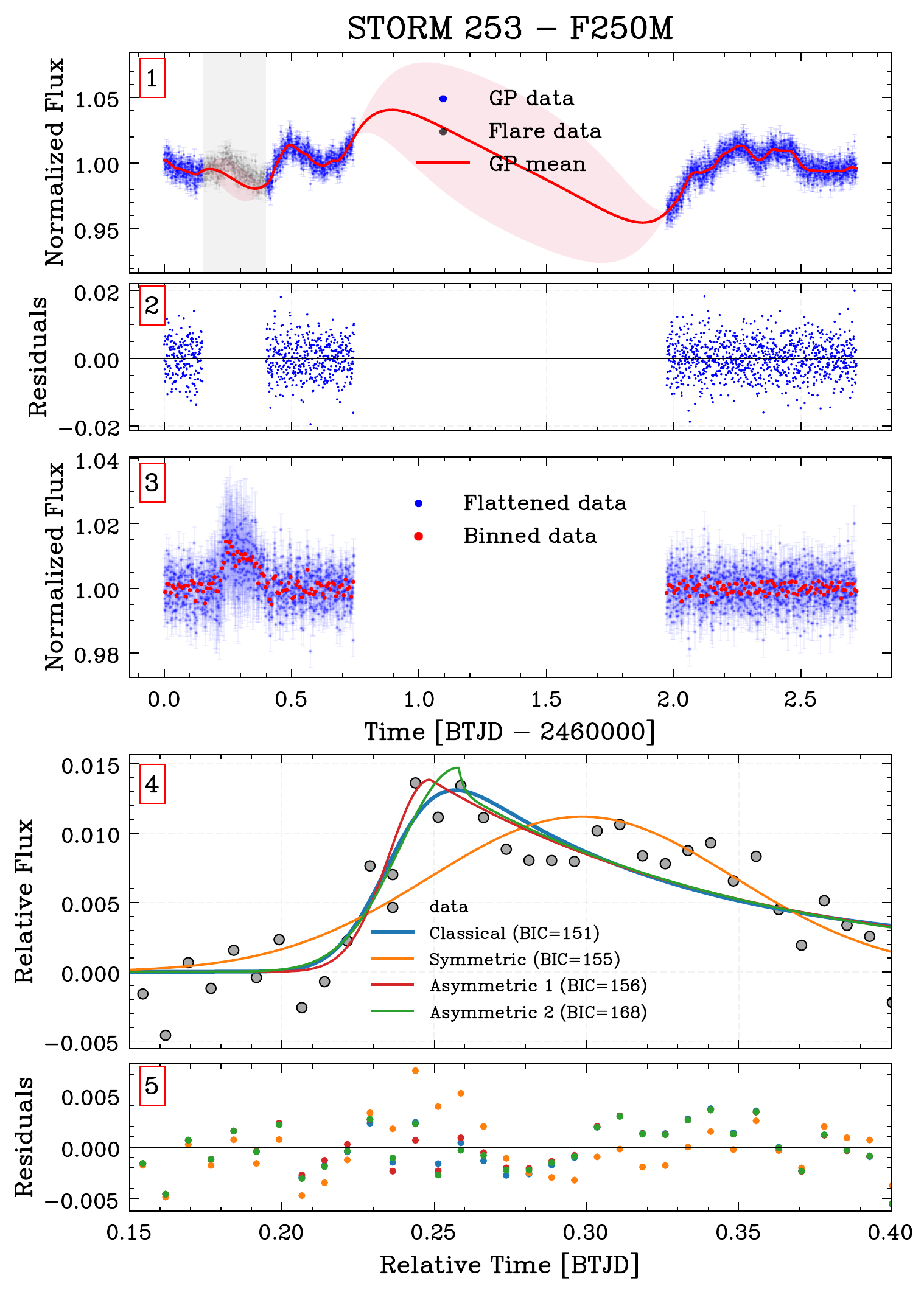}{0.87\linewidth}{}}
\caption{Full analysis for each flare, continued. Panel description from Figure \ref{fig:analysis_a} caption applies.}
\label{fig:analysis_g}
\end{figure}

\begin{figure}
\centering
\gridline{\fig{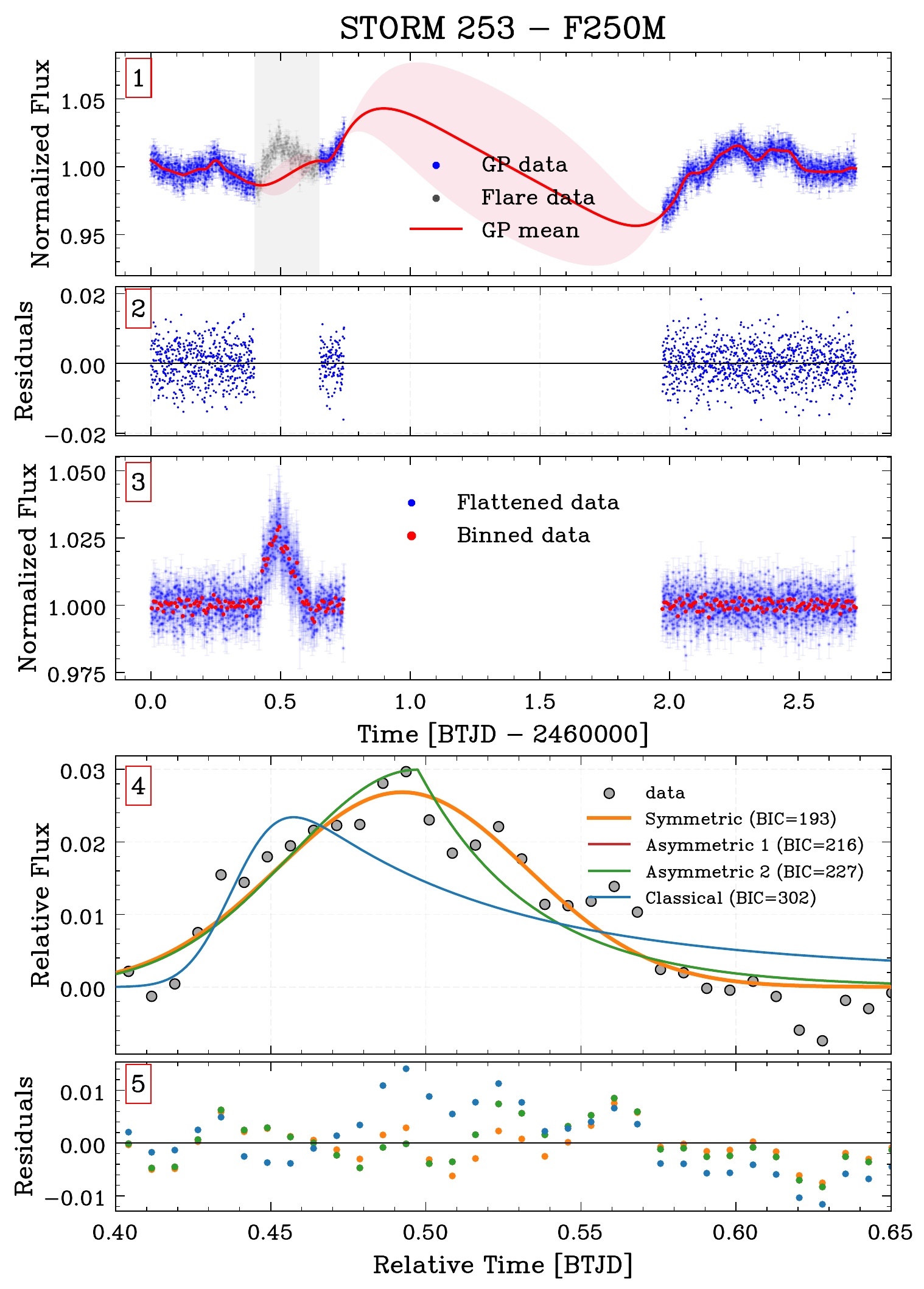}{0.8\linewidth}{}}
\vspace{-0.9cm}
\gridline{\fig{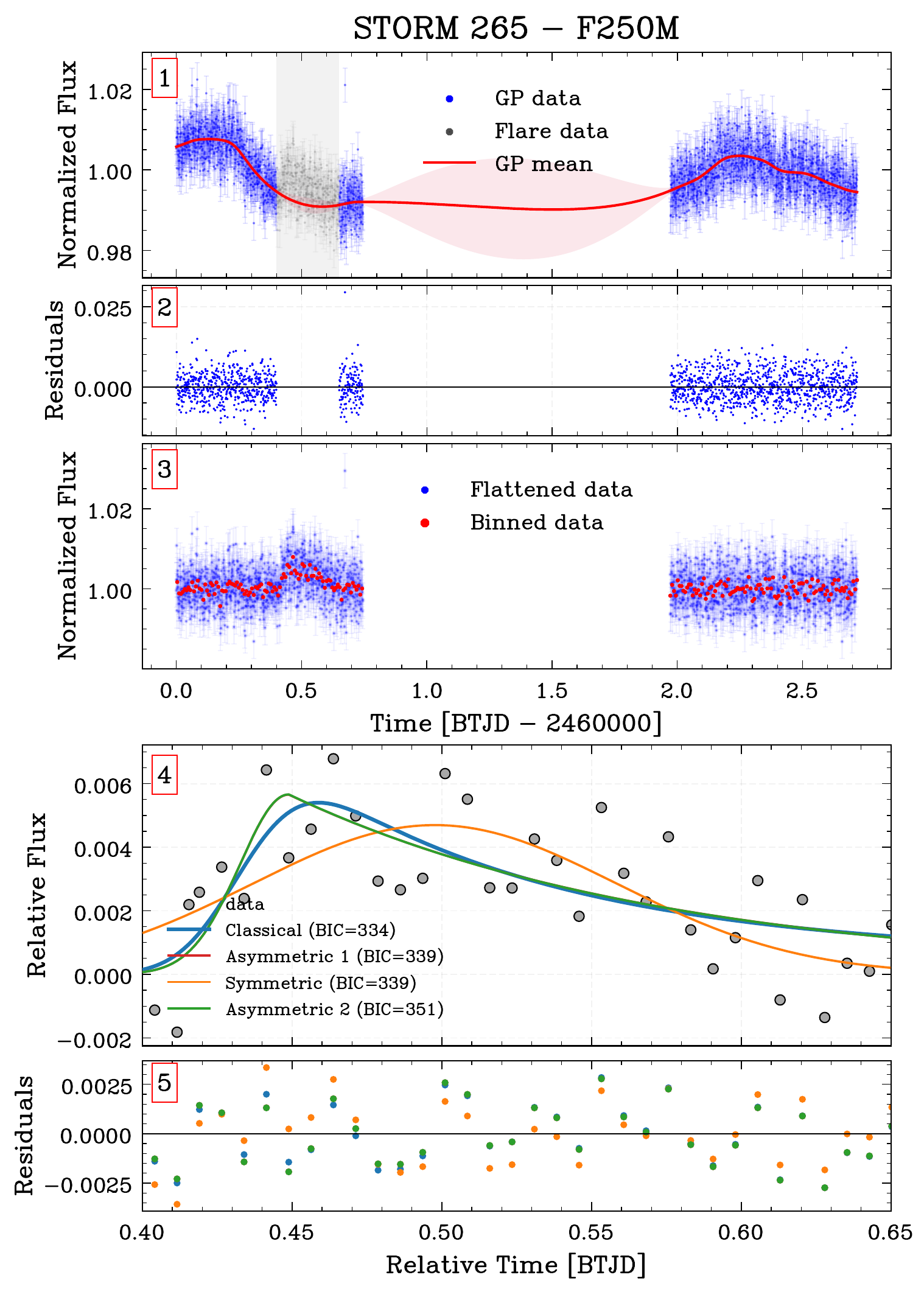}{0.8\linewidth}{}}
\caption{Full analysis for each flare, continued. 
Panel description from Figure \ref{fig:analysis_a} caption applies.}
\label{fig:analysis_h}
\end{figure}

In Figures \ref{fig:analysis_b}, \ref{fig:analysis_c}, \ref{fig:analysis_d}, \ref{fig:analysis_e}, \ref{fig:analysis_f}, \ref{fig:analysis_g} and \ref{fig:analysis_h} we show the GP and flare fits for all the remaining sources with flare candidates not already shown in the main text of this manuscript.

\clearpage
\bibliography{bib}{}
\bibliographystyle{aasjournalv7}

\end{document}